\documentclass[a4paper,11pt]{article}
\pdfoutput=1
\usepackage{jheppub}
\usepackage[T1]{fontenc}
\usepackage{mathtools}
\usepackage{float}

\title{Dark Matter Production during Pauli-Blocked Seesaw Cosmology}

\author[a]{Catarina Cosme$^1$\note{ORCID: \href{https://orcid.org/0000-0001-5148-8868}{0000-0001-5148-8868}}}

\affiliation[a]{Univ Coimbra, Faculdade de Ci\^{e}ncias e Tecnologia da Universidade de Coimbra and CFisUC,
Rua Larga, 3004-516 Coimbra, Portugal}

\emailAdd{ccosme@uc.pt}

\abstract{
We investigate heavy real-scalar Higgs-portal dark matter
production during Pauli-blocked seesaw reheating, in which a
scalar population transfers energy to the Standard Model
through right-handed neutrinos (RHNs).
Using a reheating background obtained from momentum-dependent
kinetic equations including Pauli blocking, we consider
thermal Higgs scatterings, collisions between energetic Higgs
particles from RHN decays and thermal Higgs particles
(primary hard-thermal production), and dark matter pair
annihilations. The energetic Higgs population is modeled by a
phenomenological continuous-energy-loss prescription.
For $m_s=5\,\mathrm{TeV}$ and
$T_{\max}\simeq526\,\mathrm{GeV}$, the observed relic abundance
admits low- and high-coupling solutions, corresponding to
freeze-in and freeze-out during reheating within our reduced
kinetic description. Primary hard-thermal production shifts the
required couplings and extends the viable mass range, with
solutions up to $m_s=10\,\mathrm{TeV}$ for $\kappa=10^{-3}$,
the largest mass investigated.
The high-coupling branch is potentially testable:
LZ 2025 already excludes part of the lower-mass region, while
the $5\,\mathrm{TeV}$ benchmark predicts
$\sigma_{\rm SI}\simeq2.59\times10^{-47}\,\mathrm{cm}^2$,
below the LZ 2025 limit but within the projected XLZD
sensitivity for 1000 tonne-years.
The low-coupling branch remains beyond XLZD reach throughout
the investigated mass range.
}

\begin{document}

\maketitle


\section{Introduction}
\label{sec:introduction}

The particle nature of dark matter (DM) and the origin of its
cosmological abundance remain unknown. Although observations
establish the need for DM and constrain its relic density,
no non-gravitational signal has yet been confirmed
\cite{BertoneHooperSilk2005,CirelliStrumiaZupan2024,
Planck2018Cosmology}. Understanding its origin requires
specifying both its particle interactions and the early-Universe
history in which it was produced.

The standard production paradigms are thermal freeze-out,
in which DM departs from chemical equilibrium as annihilations
become inefficient \cite{LeeWeinberg1977,GriestSeckel1991,
GondoloGelmini1991}, and freeze-in, in which a population
initially far below equilibrium is gradually produced through
feeble interactions \cite{McDonald2002,HallEtAl2010}.
Their phenomenology has been extensively reviewed
\cite{ArcadiEtAl2018Review,ArcadiEtAl2025Review,
BernalEtAl2017Review}. The distinction is sensitive to the
cosmological background: noninstantaneous reheating modifies
the expansion rate, bath temperature, and entropy dilution
\cite{GiudiceKolbRiotto2001}. In particular, when the maximum
bath temperature is below the DM mass, thermal pair production
is exponentially suppressed, permitting freeze-in at stronger
couplings \cite{CosmeCostaLebedevPRD2024,CosmeCostaLebedev2024}. Higgs-portal
realizations and their observational implications have been
studied in Refs.~\cite{ArcadiCostaGoudelisLebedev2024,
LebedevMoraisOliveiraPasechnik2025,
FeiteiraLebedevOliveira2026}.

The real-scalar Higgs portal provides a minimal framework
in which the same interaction controls production, pair
annihilation, and spin-independent nucleon scattering
\cite{ClineEtAl2013,Athron2017}. Scalar DM has been investigated
in oscillating-field scenarios \cite{CosmeRosaBertolami2018,CosmeRosaBertolami2020}
and in nonstandard thermal histories where freeze-in and
freeze-out can coexist as distinct coupling solutions
\cite{BernalCosmeTenkanenVaskonen2019,
SilvaMalpartidaEtAl2023}. Related reheating dynamics have
also been explored for fermionic Higgs-portal DM
\cite{MondalMondalYamada2026}. At sufficiently large
portal couplings, annihilations must be included even
when thermal production is strongly suppressed.

A further complication arises when reheating proceeds
through intermediate particles. Right-handed neutrinos (RHNs)
can transfer energy to the Standard Model (SM), with different
implementations studied in
Refs.~\cite{HaqueMaityMondal2025,
BernalFongZapata2026,Mambrini2026}. In the quantum-statistical
seesaw cosmology of Ref.~\cite{BernalFong2026}, RHNs produced
by scalar decays can nearly saturate the available fermionic
phase space. Pauli blocking inhibits injection into occupied
states, while redshifting opens new states. During scalar
domination this can yield an unusual heating epoch,
$T\propto a^{3/8}$. Increasing-temperature histories also
occur in other settings \cite{CoGonzalezHarigaya2020},
but here the origin is fermionic occupation effects.

The consequences for DM extend beyond the altered bath
temperature. Relativistic RHN decays inject energetic Higgs
particles and leptons that may scatter before thermalizing,
producing DM even when thermal reactions are Boltzmann
suppressed. Production from energetic reheating products
and the associated thermalization dynamics have been
investigated in Refs.~\cite{AllahverdiDrees2002,
HarigayaKawasakiMukaidaYamada2014,GarciaAmin2018,
HarigayaMukaidaYamada2019,HarigayaMukaida2014,
DreesNajjari2021,DreesNajjari2023}. In a seesaw background,
this contribution depends on both the RHN momentum distribution
and the subsequent degradation of the daughter-particle energies.

We ask how thermal and primary hard-thermal Higgs scatterings,
combined with DM pair annihilations, determine the relic
abundance of heavy scalar Higgs-portal DM during Pauli-blocked
seesaw reheating. We evolve the momentum-dependent RHN
population in a quantum-statistical cosmological background
and construct the energetic Higgs injection spectrum from RHN
decays. Its subsequent evolution is approximated by a
phenomenological continuous-energy-loss prescription rather
than a complete SM cascade. We examine the resulting coupling
solutions, their sensitivity to DM mass and energy loss,
and their direct-detection prospects in relation to LZ and XLZD
\cite{LZ2025,XLZD2025}.

The role of Pauli blocking in our analysis is encoded
in the momentum-dependent RHN distribution, which
determines both the reheating temperature history
and the injection spectrum of energetic Higgs particles.
We investigate the resulting dark matter phenomenology
in this cosmological setting, without isolating the
quantitative effect of Pauli blocking through a matched
comparison with an unblocked background.
Section~\ref{sec:model} introduces the model and
cosmological background; Sec.~\ref{sec:dm_production}
develops the DM production and annihilation terms;
Sec.~\ref{sec:numerical_results} presents the numerical
results; and Sec.~\ref{sec:phenomenology} discusses
phenomenology and uncertainties.
We conclude in Sec.~\ref{sec:conclusions}.

\section{The model and Pauli-blocked seesaw cosmology}
\label{sec:model}

We first specify the particle content and interactions, then describe the quantum-statistical RHN evolution that controls both the SM temperature history and the injection of energetic Higgs particles.

\subsection{Particle content and interactions}
\label{subsec:particle_content}

We extend the seesaw cosmology of
Refs.~\cite{BernalFongZapata2026,BernalFong2026}
by a real scalar DM candidate $s$, stabilized by an
exact $\mathbb{Z}_2$ symmetry under which only $s$ is odd.
The initial scalar population $\phi$ transfers its energy
to the SM through RHNs.

The relevant terms of the Lagrangian are
\begin{align}
-\mathcal{L} \supset {}&
\frac{1}{2}m_\phi^2\phi^2
+\frac{1}{2}\mu_s^2s^2
+\frac{\lambda_s}{4}s^4
+\frac{\lambda_{Hs}}{2}s^2H^\dagger H
\nonumber\\
&+\frac{1}{2}\sum_{i=1}^{3}
\left(M_i+\lambda_{\phi i}\phi\right)
\overline{N_i}N_i
\nonumber\\
&+\left[
\sum_{\alpha=e,\mu,\tau}
\sum_{i=1}^{3}
Y_{\alpha i}\,
\overline{L_\alpha}\widetilde H P_R N_i
+\mathrm{H.c.}
\right],
\label{eq:model_lagrangian}
\end{align}
where $H$ and $L_\alpha$ denote the SM Higgs
and lepton doublets, respectively, and
$\widetilde H=i\sigma_2H^*$. The $N_i$ are
Majorana fermions with masses $M_i$.
We work in the basis where the charged-lepton
and RHN mass matrices are diagonal, and assume
that the scalar couplings $\lambda_{\phi i}$
are also diagonal and real.

We assume an unbroken $\mathbb{Z}_2$ symmetry,
so that $\langle s\rangle=0$. After electroweak symmetry
breaking, the tree-level DM mass is
\begin{equation}
m_s^2=\mu_s^2+\frac{\lambda_{Hs}}{2}v^2,
\label{eq:dm_mass}
\end{equation}
where $v\simeq246$ GeV denotes the SM Higgs
vacuum expectation value.

We assume that the energy transfer from $\phi$
to the SM proceeds predominantly through the
two-step decay chain
\begin{equation}
\phi\longrightarrow N_iN_i,
\qquad
N_i\longrightarrow L_\alpha H
\quad\text{and conjugate channels}.
\label{eq:reheating_chain}
\end{equation}
For $m_\phi>2M_i$, the corresponding vacuum
partial decay width is
\begin{equation}
\Gamma_{\phi\to N_iN_i}
=
\frac{\lambda_{\phi i}^2 m_\phi}{16\pi}
\left(1-\frac{4M_i^2}{m_\phi^2}\right)^{3/2}.
\label{eq:phi_decay_width}
\end{equation}
Neglecting final-state masses, the total vacuum
decay width of $N_i$ into SM leptons and Higgs
particles is
\begin{equation}
\Gamma_{N_i}
=
\frac{M_i}{8\pi}(Y^\dagger Y)_{ii}.
\label{eq:rhn_decay_width}
\end{equation}

The RHN Yukawa interactions also generate the
light-neutrino masses through the type-I seesaw
mechanism,
\begin{equation}
m_\nu=-\frac{v^2}{2}YM^{-1}Y^T,
\qquad
M=\operatorname{diag}(M_1,M_2,M_3).
\label{eq:seesaw_mass}
\end{equation}

We focus on the regime in which one RHN species,
denoted by $N\equiv N_1$, dominates the reheating
process. The remaining two RHNs can account for
the observed active-neutrino mass splittings and
mixing angles, while their contribution to
reheating is assumed to be negligible.

We further assume that direct interactions of
$\phi$ with the SM Higgs and the DM scalar are
sufficiently suppressed for the energy transfer
to be dominated by the RHN portal. In particular,
interactions such as $\phi H^\dagger H$,
$\phi s^2$, and $\phi^2s^2$, which are not
forbidden by the imposed $\mathbb{Z}_2$ symmetry,
are neglected in our minimal setup. 
We assume that these additional couplings remain
sufficiently small, including their radiatively
induced contributions, so that they do not
significantly affect the reheating history or
dark matter production.


\subsection{Pauli-blocked reheating dynamics}
\label{subsec:pauli_reheating}

We adopt the quantum-statistical reheating framework
of Ref.~\cite{BernalFong2026}, extending the classical
treatment of Ref.~\cite{BernalFongZapata2026}.
An initially dominant nonrelativistic population of
scalar quasiparticles $\phi$ decays into RHNs,
which transfer energy to the SM through Yukawa interactions.

Although $\phi\to NN$ is perturbative, the produced
RHNs can accumulate in a restricted region of momentum space.
Pauli blocking suppresses decays into occupied states,
while cosmological redshifting opens new ones and
allows production to continue near saturation.
This mechanism \cite{BernalFong2026} differs from
nonperturbative fermionic preheating
\cite{GreeneKofman1999,GreeneKofman2000}.

For scalar particles approximately at rest,
the two daughter RHNs are produced with
equal and opposite momenta, whose magnitude is

\begin{equation}
p_\star=\frac{m_\phi}{2}\beta_N,
\qquad
\beta_N=
\sqrt{1-\frac{4M_N^2}{m_\phi^2}}.
\label{eq:rhn_injection_momentum}
\end{equation}

In the simplified kinetic description, the
momentum distribution of the RHNs evolves as
\cite{BernalFong2026}

\begin{equation}
\begin{split}
\left(
\frac{\partial}{\partial t}
-Hp_N\frac{\partial}{\partial p_N}
\right)f_N(p_N,t)
={}&
\frac{2\pi^2\Gamma_\phi n_\phi}{p_\star^2}
\delta(p_N-p_\star)
\left[1-f_N(p_\star,t)\right]
\\
&-\Gamma_N\frac{M_N}{E_N}f_N(p_N,t),
\end{split}
\label{eq:rhn_kinetic_equation}
\end{equation}
where $n_\phi$ is the scalar number density,
$E_N=\sqrt{p_N^2+M_N^2}$, and $f_N$ is the
occupation number per helicity state, with
equal populations of the two RHN helicities.
The first term describes Pauli-suppressed
injection, whereas the second accounts for
RHN decays, including the Lorentz time-dilation
factor $M_N/E_N$.
Eq.~\eqref{eq:rhn_kinetic_equation}
neglects inverse reactions in the
$\phi\leftrightarrow NN$ collision term.
The complete quantum-statistical treatment,
including inverse processes and the momentum
distribution of the parent scalar, is discussed
in Ref.~\cite{BernalFong2026}.

The efficiency of phase-space filling can be
characterized by the parameter

\begin{equation}
\Xi(a)\simeq
\frac{2\pi^2\Gamma_\phi n_\phi(a)}
{H(a)p_\star^3}.
\label{eq:pauli_saturation_parameter}
\end{equation}
Here $\Xi\gg1$ characterizes strong Pauli
saturation, whereas $\Xi\ll1$ describes
inefficient filling. During scalar domination,
$n_\phi\propto a^{-3}$ and $H\propto a^{-3/2}$
imply $\Xi\propto a^{-3/2}$.
These are approximate saturation-regime scalings,
not identities for arbitrary initial conditions.

In the idealized fully saturated limit,
neglecting RHN decays during the filling stage,
the distribution approaches
\cite{BernalFong2026}

\begin{equation}
f_N(p,a)\simeq1,
\qquad
p_\star\frac{a_I}{a}
\lesssim p\lesssim p_\star,
\label{eq:rhn_saturated_band}
\end{equation}
where $a_I$ is the initial scale factor.
The corresponding number density is

\begin{equation}
n_N(a)\simeq n_N^{\rm sat}
\left[
1-\left(\frac{a_I}{a}\right)^3
\right],
\qquad
n_N^{\rm sat}=
\frac{p_\star^3}{3\pi^2}.
\label{eq:rhn_saturation_density}
\end{equation}

The physical RHN number density can therefore
remain approximately constant despite expansion,
leading to the heating phase discussed below.
These analytical expressions illustrate the
saturation regime. In our numerical analysis,
the RHN momentum distribution is evolved
without assuming complete Pauli saturation.


\subsection{Cosmological evolution and temperature history}
\label{subsec:temperature_history}

Following Refs.~\cite{BernalFongZapata2026,BernalFong2026},
we describe energy transfer between the nonrelativistic
scalar population, RHNs, and SM radiation, with densities
$\rho_\phi$, $\rho_N$, and $\rho_R$. The subdominant
DM energy density is neglected in the background.
Neglecting the pressure of the nonrelativistic
scalar population, the energy equations are

\begin{align}
\dot{\rho}_\phi+3H\rho_\phi
&=-Q_{\phi N},
\nonumber\\
\dot{\rho}_N+3H(\rho_N+P_N)
&=Q_{\phi N}-\Gamma_N M_N n_N,
\nonumber\\
\dot{\rho}_R+4H\rho_R
&=\Gamma_N M_N n_N,
\label{eq:energy_evolution}
\end{align}
Here $P_N$ denotes the RHN pressure, while
$Q_{\phi N}$ is the net energy-transfer rate
from the scalar population to the RHNs.
It is obtained from the energy moment of
the $\phi\leftrightarrow NN$ collision term,
\[
Q_{\phi N}(t)=
g_N\int\frac{d^3p_N}{(2\pi)^3}\,
E_N\,\mathcal C_{\phi\leftrightarrow NN}
[f_\phi,f_N](p_N,t),
\]
where $\mathcal C_{\phi\leftrightarrow NN}$
includes Pauli blocking and inverse reactions,
and $g_N=2$. Positive $Q_{\phi N}$ corresponds
to net energy transfer from $\phi$ to the RHNs.
The expansion rate is determined by the
Friedmann equation,

\begin{equation}
H^2=
\frac{\rho_\phi+\rho_N+\rho_R}{3M_P^2},
\label{eq:friedmann_reheating}
\end{equation}
where $M_P$ denotes the reduced Planck mass.

The RHN energy density and pressure are obtained
from their momentum distribution $f_N(p,t)$,

\begin{align}
\rho_N &=
\frac{g_N}{2\pi^2}
\int_0^\infty dp\,p^2E_N f_N(p,t),
\nonumber\\
P_N &=
\frac{g_N}{6\pi^2}
\int_0^\infty dp\,
\frac{p^4}{E_N}f_N(p,t),
\label{eq:rhn_energy_pressure}
\end{align}
with $g_N=2$ for a Majorana RHN. The momentum
dependence is particularly relevant when
$m_\phi\gg M_N$, since the RHNs are initially
highly relativistic and subsequently lose
momentum through cosmological redshifting.

The radiation source in
Eq.~\eqref{eq:energy_evolution} accounts for
the Lorentz time dilation of RHN decays.
An RHN with energy $E_N$ decays at a rate
$\Gamma_N M_N/E_N$, transferring approximately
its entire energy to SM particles. The energy
injection rate per RHN is therefore
$\Gamma_N M_N$, independently of its momentum.
As in the approximate background treatment
of Ref.~\cite{BernalFong2026}, we neglect
inverse RHN decays, final-state masses, and
thermal corrections to the RHN decay rate.

Since the injected SM particles need not thermalize
immediately, we distinguish thermal and nonthermal
radiation components,

\begin{equation}
\rho_R=\rho_{\rm th}+\rho_{\rm nt},
\label{eq:radiation_components}
\end{equation}
where both components contribute to the total
radiation energy density, with
$P_R\simeq\rho_R/3$. The temperature of the
thermal bath is defined through

\begin{equation}
\rho_{\rm th}(T)=
\frac{\pi^2}{30}g_*(T)T^4,
\label{eq:radiation_temperature}
\end{equation}
where $g_*(T)$ denotes the effective number
of relativistic degrees of freedom.

For the background evolution, we adopt the
efficient-thermalization approximation

\begin{equation}
\rho_{\rm nt}\ll\rho_R,
\qquad
\rho_{\rm th}\simeq\rho_R,
\label{eq:thermalization_approximation}
\end{equation}
following Ref.~\cite{BernalFong2026}.
A subdominant population of energetic Higgs particles
may still produce DM before thermalizing. We include
this contribution in Sec.~\ref{subsec:hard_production}
without its backreaction on the thermal history;
the approximation is discussed in
Sec.~\ref{sec:phenomenology}.

As shown in Ref.~\cite{BernalFong2026}, strong
Pauli saturation during scalar domination can
produce an unusual heating epoch. With
$H\propto a^{-3/2}$ and approximately constant
$n_N$, the SM energy-injection rate
$\Gamma_N M_N n_N$ is also approximately constant.

Assuming negligible initial radiation and
approximately constant effective relativistic
degrees of freedom, the radiation energy
density then grows as $\rho_R\propto a^{3/2}$,
corresponding to

\begin{equation}
T(a)\propto a^{3/8}.
\label{eq:temperature_heating_scaling}
\end{equation}
This behavior contrasts with conventional
matter-dominated reheating, for which
$T\propto a^{-3/8}$
\cite{GiudiceKolbRiotto2001}.
Approximately constant-temperature phases
can instead arise in dilute seesaw reheating
\cite{BernalFongZapata2026} and in scenarios
involving a long-lived intermediate scalar
\cite{Mambrini2026}, although the underlying
energy-transfer mechanisms differ.
The increasing
temperature persists while scalar domination
and strong Pauli saturation remain effective.

Following Ref.~\cite{BernalFong2026}, we
denote by $a_\phi$ the scale factor at
which the scalar and RHN energy densities
become equal,
$\rho_\phi(a_\phi)=\rho_N(a_\phi)$.
If strong saturation persists until this
transition, the radiation temperature
reaches its maximum approximately at
$a=a_\phi$. In the relativistic-RHN and
strong-saturation limits, the corresponding
analytical estimate is

\begin{equation}
T_{\max}^4\simeq
\frac{60\beta_N}
{11\sqrt{3}\pi^3g_*(T_{\max})}
M_P\Gamma_N M_N m_\phi.
\label{eq:maximum_temperature}
\end{equation}

The independence of $\Gamma_\phi$ holds in the
strong-saturation limit, not generically.
Incomplete saturation, initial radiation, and
deviations from the limiting assumptions can
modify $T_{\max}$, which we determine numerically.

After scalar domination, the RHN population may
pass through relativistic and nonrelativistic
domination before SM radiation takes over.
When these stages are well separated, the
limiting temperature scalings are
\cite{BernalFongZapata2026,BernalFong2026}

\begin{equation}
T(a)\propto
\begin{cases}
a^{-1/4},
& \text{relativistic-RHN domination},
\\[2pt]
a^{-3/8},
& \text{nonrelativistic-RHN domination},
\\[2pt]
a^{-1},
& \text{SM radiation domination}.
\end{cases}
\label{eq:temperature_later_epochs}
\end{equation}

The final scaling assumes approximately
constant entropy degrees of freedom.
These expressions characterize limiting
regimes rather than a universal sequence
of cosmological epochs.

Once the scalar population has become
negligible, we define the onset of SM
radiation domination by

\begin{equation}
\rho_R(a_{\rm rh})=\rho_N(a_{\rm rh}),
\label{eq:reheating_equality}
\end{equation}
and the reheating temperature by
$T_{\rm rh}\equiv T(a_{\rm rh})$.
When the RHNs become nonrelativistic
before reheating is completed, the
corresponding analytical estimate is
\cite{BernalFong2026}

\begin{equation}
T_{\rm rh}^2\simeq
\frac{6}{\pi}
\sqrt{\frac{2}{5g_*(T_{\rm rh})}}
M_P\Gamma_N.
\label{eq:reheating_temperature}
\end{equation}

Thus, $T_{\max}$ characterizes the hottest stage,
whereas $T_{\rm rh}$ marks SM radiation domination.
The limiting results follow
Refs.~\cite{BernalFongZapata2026,BernalFong2026};
our numerical analysis instead evolves the RHN
momentum distribution to obtain both the thermal
history and energetic Higgs injection.

\section{Dark matter production}
\label{sec:dm_production}

We consider the real scalar $s$ produced through the
Higgs portal of Sec.~\ref{subsec:particle_content},
\begin{equation}
V\supset
\frac{\lambda_{Hs}}{2}s^2H^\dagger H.
\label{eq:dm_portal_interaction}
\end{equation}
For $T_{\max}<m_s$, thermal pair production is
suppressed and freeze-in can occur at larger couplings
\cite{CosmeCostaLebedevPRD2024,CosmeCostaLebedev2024,
ArcadiCostaGoudelisLebedev2024,
LebedevMoraisOliveiraPasechnik2025,
FeiteiraLebedevOliveira2026}.

Besides thermal collisions, RHN decays inject energetic
Higgs particles that can produce DM before thermalization
\cite{HarigayaKawasakiMukaidaYamada2014,
GarciaAmin2018,HarigayaMukaidaYamada2019}.
We assume negligible initial DM, no relevant direct
production from $\phi$ decays or other interactions,
and negligible DM backreaction on the cosmological
background. We evaluate thermal and primary hard-thermal
sources and combine them with pair annihilations and
entropy generation to determine the final abundance.

\subsection{Production from the thermal bath}
\label{subsec:thermal_production}

For multi-TeV DM, the center-of-mass energies relevant
to pair production can exceed the electroweak scale.
At leading order, we describe the Higgs doublet by
its four real scalar components,

\begin{equation}
H^\dagger H=
\frac{1}{2}\sum_{a=1}^{4}h_a^2.
\label{eq:higgs_real_components}
\end{equation}
The portal interaction becomes

\begin{equation}
V\supset
\frac{\lambda_{Hs}}{4}s^2
\sum_{a=1}^{4}h_a^2.
\label{eq:portal_real_components}
\end{equation}
The leading contact process responsible for thermal dark matter
pair production is
\begin{equation}
h_a h_a\longrightarrow ss,
\qquad a=1,\ldots,4.
\label{eq:thermal_scattering_process}
\end{equation}
For each Higgs component, the tree-level matrix element satisfies
\begin{equation}
|\mathcal M(h_a h_a\to ss)|^2
=\lambda_{Hs}^2.
\label{eq:thermal_matrix_element}
\end{equation}
Neglecting the incoming Higgs masses, the corresponding cross
section is

\begin{equation}
\sigma_{h_a h_a\to ss}(\hat s)=
\frac{\lambda_{Hs}^2}{32\pi\hat s}
\sqrt{1-\frac{4m_s^2}{\hat s}},
\qquad
\hat s\geq4m_s^2,
\label{eq:thermal_cross_section}
\end{equation}
where the symmetry factor for the two identical final-state
particles is included.

We denote by $\gamma_{\rm tt}$ the total number of thermal
pair-production reactions per unit physical volume and time,
summed over the four real Higgs components. The dark matter
number-density source is
\begin{equation}
\mathcal C_{\rm tt}(T)=
2\gamma_{\rm tt}(T),
\label{eq:thermal_source_definition}
\end{equation}
since each reaction produces two dark matter particles.
Using Maxwell-Boltzmann distributions for the incoming Higgs
particles, and including the initial-state symmetry factors,
the reaction density becomes \cite{GondoloGelmini1991}

\begin{align}
\gamma_{\rm tt}(T)
={}&
\frac{\lambda_{Hs}^2T^4}{256\pi^5}
\int_{2m_s/T}^{\infty}dx\,
x^2K_1(x)
\nonumber\\
&\times
\sqrt{1-\frac{4m_s^2}{x^2T^2}},
\label{eq:thermal_reaction_density}
\end{align}
where $K_1$ is the modified Bessel function of the second kind.
For the contact interaction considered here, the integral can
also be expressed as
\begin{equation}
\mathcal C_{\rm tt}(T)=
\frac{\lambda_{Hs}^2m_s^2T^2}{64\pi^5}
K_1^2\left(\frac{m_s}{T}\right).
\label{eq:thermal_source_exact_MB}
\end{equation}
This expression is exact within the Maxwell-Boltzmann
approximation, for massless Higgs degrees of freedom and the
leading contact interaction.
In the strongly Boltzmann-suppressed limit, $m_s/T\gg1$,
it reduces to

\begin{equation}
\mathcal C_{\rm tt}(T)\simeq
\frac{\lambda_{Hs}^2m_sT^3}{128\pi^4}
\exp\left(-\frac{2m_s}{T}\right).
\label{eq:thermal_source_asymptotic}
\end{equation}
The asymptotic result agrees with
Ref.~\cite{CosmeCostaLebedev2024} for the same portal
normalization. Thermal production is concentrated near the
highest bath temperatures, but its final yield also depends
on the duration of that epoch, expansion, and subsequent
entropy injection. In particular, the heating stage
$T\propto a^{3/8}$ cannot be treated as monotonic cooling
or as an entropy-conserving evolution.

Eqs.~\eqref{eq:thermal_source_definition}-\eqref{eq:thermal_source_asymptotic}
neglect electroweak thermal masses, quantum-statistical
corrections to the incoming Higgs distributions, and
subleading symmetry-breaking effects. These approximations
are best justified when the relevant scattering energies
exceed the electroweak scale; contributions near or below
the crossover require separate assessment.

\subsection{Production involving energetic Higgs particles}
\label{subsec:hard_production}

RHN decays also inject energetic Higgs particles that
can produce dark matter through scatterings. The chain is
\begin{equation}
\phi\longrightarrow NN,
\qquad
N\longrightarrow LH,
\label{eq:hard_higgs_decay_chain}
\end{equation}
including charge-conjugate decay channels. When
$m_\phi\gg M_N$, the relativistic RHNs inject Higgs
particles with energies well above the bath temperature.
Before thermalization, these particles can participate in
\begin{equation}
h_{\rm hard}+h_{\rm th}
\longrightarrow ss,
\label{eq:hard_thermal_process}
\end{equation}
as well as
\begin{equation}
h_{\rm hard}+h_{\rm hard}
\longrightarrow ss.
\label{eq:hard_hard_process}
\end{equation}
We call these channels hard-thermal and hard-hard,
respectively.

The relative importance of thermal-thermal,
hard-thermal, and hard-hard channels has been studied
in Refs.~\cite{AllahverdiDrees2002,
HarigayaKawasakiMukaidaYamada2014,
GarciaAmin2018,HarigayaMukaidaYamada2019},
with thermalization spectra examined in
Ref.~\cite{DreesNajjari2021}. Here the energetic
Higgs source is fixed by the nonthermal RHN distribution
of Sec.~\ref{subsec:pauli_reheating}.

\subsubsection{Energetic Higgs injection from RHN decays}
\label{subsubsec:higgs_injection}

The injection spectrum is obtained by convolving the
RHN momentum distribution of Sec.~\ref{subsec:pauli_reheating}
with the momentum-dependent decay rate.

For an RHN with physical momentum $p_N$ and energy

\begin{equation}
E_N=\sqrt{p_N^2+M_N^2},
\label{eq:rhn_energy_hard}
\end{equation}
the decay rate in cosmic time is
\begin{equation}
\Gamma_N^{\rm lab}(p_N)=
\Gamma_N\frac{M_N}{E_N}.
\label{eq:rhn_lab_decay_rate}
\end{equation}
For massless final-state particles, the daughter Higgs
energy in the cosmological frame lies between
\begin{equation}
E_H^-=\frac{E_N-p_N}{2},
\qquad
E_H^+=\frac{E_N+p_N}{2}.
\label{eq:higgs_energy_endpoints}
\end{equation}

For an unpolarized RHN and an isotropic two-body decay in its
rest frame, the daughter energy distribution is
\begin{equation}
\frac{dP_H}{dE}=
\frac{1}{p_N}
\Theta(E-E_H^-)
\Theta(E_H^+-E),
\label{eq:higgs_decay_energy_distribution}
\end{equation}
where $\Theta(x)$ denotes the Heaviside step function,
equal to unity for $x>0$ and zero for $x<0$. The zero-momentum limit is understood as a distribution
concentrated at $E=M_N/2$.
We denote by $\mathcal J_H(E,t)$ the number of Higgs particles
injected per unit physical volume, time, and energy, summed
over the Higgs-doublet degrees of freedom.

For a Majorana RHN with two equally populated
helicity states, the convolution yields
\cite{GarciaAmin2018,DreesNajjari2021}
\begin{align}
\mathcal J_H(E,t)
={}&
\frac{g_N}{2\pi^2}
\int_0^\infty dp_N\,p_N^2
f_N(p_N,t)
\nonumber\\
&\times
\Gamma_N\frac{M_N}{E_N}
\frac{
\Theta(E-E_H^-)
\Theta(E_H^+-E)
}{p_N},
\label{eq:higgs_injection_spectrum}
\end{align}
where $g_N=2$.
This expression assumes that each RHN decay produces one
Higgs-doublet quantum and that the decay products can be
treated as massless.

Integrating the injection spectrum over the Higgs energy gives
\begin{equation}
\int_0^\infty dE\,
\mathcal J_H(E,t)
=
\Gamma_NM_N
\int\frac{g_Nd^3p_N}{(2\pi)^3}
\frac{f_N(p_N,t)}{E_N}.
\label{eq:higgs_number_injection}
\end{equation}
Likewise, the energy injected into Higgs particles satisfies

\begin{equation}
\int_0^\infty dE\,
E\mathcal J_H(E,t)
=
\frac{1}{2}\Gamma_NM_Nn_N(t).
\label{eq:higgs_energy_injection}
\end{equation}
The remaining half of the energy is carried by the accompanying
lepton in the massless two-body limit.

These identities provide normalization checks on the
momentum-dependent injection spectrum.
The expressions above apply in the electroweak-symmetric limit.
If the relevant production occurs after electroweak symmetry
breaking, the physical Higgs, longitudinal gauge-boson, and
other accessible decay channels must be treated consistently.

\subsubsection{Hard-thermal scattering}
\label{subsubsec:hard_thermal_rate}

We calculate hard-thermal Higgs-portal production
from the RHN decay spectrum, following the
momentum-dependent treatment of energetic particles
in Refs.~\cite{HarigayaMukaidaYamada2019,
DreesNajjari2023}. We define the nonthermal
energy spectrum of each real Higgs component as
\begin{equation}
\mathcal N_a(E,t)\equiv
\frac{dn_{h_a}^{\rm nt}}{dE},
\qquad a=1,\ldots,4.
\label{eq:hard_higgs_spectrum_definition}
\end{equation}
Summing over the four components gives the
total nonthermal Higgs spectrum,
\begin{equation}
\mathcal N_H(E,t)=
\sum_{a=1}^{4}\mathcal N_a(E,t).
\label{eq:hard_higgs_total_spectrum}
\end{equation}
In the electroweak-symmetric limit, where the
four components are assumed to be equally populated,
their individual spectra satisfy
\begin{equation}
\mathcal N_a(E,t)=
\frac{1}{4}\mathcal N_H(E,t).
\label{eq:hard_higgs_equal_components}
\end{equation}

We now consider the scattering of an energetic
Higgs particle with energy $E$ and a thermal
Higgs particle with energy $\epsilon$.
Neglecting their masses, the squared
center-of-mass energy is
\begin{equation}
\hat s=
2E\epsilon(1-\cos\theta),
\label{eq:hard_thermal_mandelstam}
\end{equation}
where $\theta$ denotes the angle between their
momenta. Production of a dark matter pair requires
\begin{equation}
\hat s\geq4m_s^2.
\label{eq:hard_thermal_threshold}
\end{equation}

Since the maximum center-of-mass energy squared
is $\hat s_{\max}=4E\epsilon$, this condition
can only be satisfied if
\begin{equation}
E\epsilon\geq m_s^2.
\label{eq:hard_thermal_energy_condition}
\end{equation}

For thermal Higgs particles with characteristic
energies $\epsilon\sim T$, the corresponding
parametric condition is
\begin{equation}
ET\gtrsim m_s^2.
\label{eq:hard_thermal_parametric_threshold}
\end{equation}
Energetic Higgs particles can therefore produce
heavy dark matter even when the thermal bath
temperature remains below the dark matter mass.

The scattering rate of an energetic Higgs component
$h_a$ against the corresponding thermal component
is given by
\begin{align}
\Gamma_{{\rm ht},a}(E,T)
={}&
\int\frac{d^3k}{(2\pi)^3}
f_{h_a}^{\rm eq}(\epsilon,T)
\nonumber\\
&\times
v_{\rm M}
\sigma_{h_ah_a\to ss}(\hat s),
\label{eq:hard_thermal_single_rate}
\end{align}
where the M{\o}ller velocity for massless incoming
particles is
\begin{equation}
v_{\rm M}=1-\cos\theta.
\label{eq:hard_thermal_moller_velocity}
\end{equation}
The equilibrium distribution of the thermal
Higgs particles is
\begin{equation}
f_{h_a}^{\rm eq}(\epsilon,T)=
\frac{1}{e^{\epsilon/T}-1}.
\label{eq:higgs_thermal_distribution}
\end{equation}
For the numerical evaluation of the primary
hard-thermal source, we use the Maxwell-Boltzmann
approximation,
$f_{h_a}^{\rm eq}(\epsilon,T)\simeq e^{-\epsilon/T}$.
The impact of retaining Bose-Einstein statistics
is examined in Sec.~\ref{sec:theory-uncertainties}.

Integrating over the nonthermal Higgs spectrum and
summing over the four components gives the total
hard-thermal reaction density
\cite{GarciaAmin2018,HarigayaMukaidaYamada2019},
\begin{equation}
\gamma_{\rm ht}(t)=
\sum_{a=1}^{4}
\int dE\,
\mathcal N_a(E,t)
\Gamma_{{\rm ht},a}(E,T(t)).
\label{eq:hard_thermal_reaction_density}
\end{equation}
Since each scattering produces two dark matter
particles, the corresponding number-density
source is
\begin{equation}
\mathcal C_{\rm ht}(t)=
2\gamma_{\rm ht}(t).
\label{eq:hard_thermal_source}
\end{equation}
Each energetic Higgs component scatters against
its corresponding thermal component. No
initial-state symmetry factor of $1/2$ is required
for the mixed hard-thermal contribution, since
the two incoming populations are distinguished
by their phase-space domains.

Unlike purely thermal production, this source
depends on both the time-dependent Higgs spectrum
and the bath temperature.


\subsubsection{Evolution of the energetic Higgs population}
\label{subsubsec:hard_higgs_evolution}

The energy spectrum of Higgs particles injected by
RHN decays evolves as these particles propagate through
the thermal plasma. Cosmological expansion redshifts
their momenta, while interactions with the surrounding
plasma lead to energy loss and redistribution.
In addition, dark matter-producing scatterings can
deplete the energetic Higgs population.

The thermalization of energetic decay products
through gauge-mediated interactions and
medium-induced splittings has been investigated
in Refs.~\cite{HarigayaMukaida2014,
HarigayaMukaidaYamada2019,
DreesNajjari2021,DreesNajjari2023}.
These processes can generate nonthermal particle
cascades whose energy spectra differ substantially
from those of the primary decay products.

Rather than solving the full microscopic cascade,
we adopt a simplified continuous-energy-loss
description, motivated by the parametric behavior
of medium-induced splittings subject to the
Landau-Pomeranchuk-Migdal (LPM) effect
\cite{LandauPomeranchuk1953,Migdal1956,
ArnoldMooreYaffe2003}.
We parametrize the effective fractional
energy-loss rate as
\begin{equation}
\Gamma_E(E,T)=
\kappa T\sqrt{\frac{T}{E}}.
\label{eq:higgs_energy_loss_rate}
\end{equation}

The dimensionless parameter $\kappa$ encodes the
strength of effective energy loss. In a weakly
coupled thermal plasma, the rate of LPM-suppressed
gauge-mediated splittings scales parametrically as
$\Gamma_{\rm split}(E)\sim
\alpha^2 T\sqrt{T/E}$, where $\alpha$ denotes
the relevant gauge coupling
\cite{HarigayaMukaida2014,
HarigayaMukaidaYamada2019,DreesNajjari2021}.
This motivates considering values of $\kappa$
comparable in order of magnitude to squared
Standard Model gauge couplings. However,
the effective continuous-energy-loss coefficient
cannot be identified directly with the
microscopic splitting rate, since the latter
depends on the particle species and the
development of the thermalization cascade.
We therefore treat $\kappa$ as a phenomenological
parameter, adopting $\kappa=10^{-3}$ as a
reference value and investigating its
dependence in Sec.~\ref{sec:kappa-dependence}.

The corresponding continuous energy-loss
coefficient is
\begin{equation}
b(E,T)\equiv
-\left.\frac{dE}{dt}\right|_{\rm loss}
=
E\Gamma_E(E,T)
=
\kappa T^{3/2}\sqrt{E}.
\label{eq:higgs_energy_loss_coefficient}
\end{equation}
We apply the continuous-loss description only above
a matching energy separating the nonthermal population
from the thermal bath,
\begin{equation}
E_{\rm match}(T)=
\xi T,
\qquad \xi>1.
\label{eq:hard_thermal_matching_energy}
\end{equation}
Above this scale, the energetic-particle
description is assumed to remain applicable,
while particles whose energies fall below
$E_{\rm match}$ are incorporated into the
thermal sector within our reduced treatment.
The parameter $\xi$ thus specifies the
separation between the two populations.
The resulting predictions should be
sufficiently insensitive to reasonable
variations of this matching scale.

The evolution of the nonthermal energy spectrum
of each real Higgs component is described by
\begin{align}
\frac{\partial\mathcal N_a}{\partial t}
+3H\mathcal N_a
-H\frac{\partial}{\partial E}
\left(E\mathcal N_a\right)
={}&
\mathcal J_a(E,t)
\nonumber\\
&+
\frac{\partial}{\partial E}
\left[b(E,T)\mathcal N_a\right]
\nonumber\\
&-
\Gamma_{{\rm ht},a}(E,T)\mathcal N_a
\nonumber\\
&-
\Gamma_{{\rm hh},a}(E,t)\mathcal N_a,
\label{eq:hard_higgs_transport}
\end{align}
for $E>E_{\rm match}(T)$.
Here, $\mathcal J_a(E,t)$ denotes the primary
Higgs injection spectrum from RHN decays.
In the electroweak-symmetric limit, assuming
equal injection into the four Higgs components,
\begin{equation}
\mathcal J_a(E,t)=
\frac{1}{4}\mathcal J_H(E,t).
\label{eq:higgs_component_injection}
\end{equation}
The left-hand side of Eq.~\eqref{eq:hard_higgs_transport}
describes evolution, dilution, and redshifting;
the right-hand side contains injection, energy loss,
and depletion through hard-thermal and hard-hard
scatterings, with $\Gamma_{{\rm hh},a}$ defined
in Eq.~\eqref{eq:hard_hard_depletion_rate}.

The transport equation neglects secondary splittings
and interspecies conversions, which require a microscopic
cascade treatment \cite{DreesNajjari2021,DreesNajjari2023}.
It also assumes that particles reaching $E_{\rm match}$
can join the thermal bath without significantly distorting
its distribution.

When energy loss is much faster than the
cosmological evolution and dark matter-producing
scatterings do not significantly deplete the
energetic population, the transport equation
can be simplified using a quasi-stationary
approximation. Neglecting the time-dependent,
expansion, and dark matter depletion terms
in Eq.~\eqref{eq:hard_higgs_transport} gives
\begin{equation}
\frac{\partial}{\partial E}
\left[b(E,T)\mathcal N_a(E,t)\right]
\simeq-\mathcal J_a(E,t).
\label{eq:hard_higgs_stationary_equation}
\end{equation}
Assuming that the energy flux vanishes at the
upper end of the injection spectrum, integration
over energy yields
\begin{equation}
\mathcal N_a(E,t)\simeq
\frac{1}{b(E,T)}
\int_E^\infty dE'\,
\mathcal J_a(E',t).
\label{eq:hard_higgs_steady_state}
\end{equation}
The validity of this approximation requires
the energy-loss timescale to be much shorter
than both the Hubble time and the characteristic
timescale over which the injection spectrum
evolves. In addition, the depletion rate
through dark matter-producing scatterings
must remain subdominant,
\begin{equation}
\Gamma_{{\rm ht},a}
+\Gamma_{{\rm hh},a}
\ll\Gamma_E,
\label{eq:hard_higgs_depletion_condition}
\end{equation}
over the energies that dominate dark matter
production.

This quasi-stationary solution remains an
approximation to the primary spectrum, not a
full SM cascade.


\subsubsection{Hard-hard scattering}
\label{subsubsec:hard_hard_scattering}

In addition to hard-thermal production,
dark matter can be generated through
collisions between two energetic Higgs particles.
The role of such hard-hard scatterings during
reheating has been investigated in
Refs.~\cite{AllahverdiDrees2002,
HarigayaMukaidaYamada2019}.
Here, we evaluate this contribution using
the nonthermal Higgs spectra introduced above.

Assuming isotropic nonthermal distributions,
the hard-hard reaction density is
\begin{align}
\gamma_{\rm hh}(t)
={}&
\frac{1}{2}
\sum_{a=1}^{4}
\int dE_1\,dE_2\,
\mathcal N_a(E_1,t)
\mathcal N_a(E_2,t)
\nonumber\\
&\times
\int_{-1}^{1}
\frac{d\cos\theta}{2}\,
v_{\rm M}
\sigma_{h_ah_a\to ss}(\hat s),
\label{eq:hard_hard_reaction_density}
\end{align}
where the squared center-of-mass energy is
\begin{equation}
\hat s=
2E_1E_2(1-\cos\theta),
\label{eq:hard_hard_mandelstam}
\end{equation}
with $\theta$ denoting the angle between
the incoming Higgs momenta.
The cross section is the same elementary
cross section introduced in
Eq.~\eqref{eq:thermal_cross_section},
while $v_{\rm M}$ is the M{\o}ller velocity
defined in
Eq.~\eqref{eq:hard_thermal_moller_velocity}.
The factor $1/2$ accounts for the identical
incoming particles and avoids double counting
of scattering pairs.

Since each scattering produces two dark matter
particles, the corresponding number-density
source is
\begin{equation}
\mathcal C_{\rm hh}(t)=
2\gamma_{\rm hh}(t).
\label{eq:hard_hard_source}
\end{equation}
The same collisions also remove energetic
Higgs particles from the nonthermal population.
Consistently with the transport equation
in Eq.~\eqref{eq:hard_higgs_transport},
we define the hard-hard depletion rate
for a Higgs component $h_a$ with energy
$E_1$ as
\begin{align}
\Gamma_{{\rm hh},a}(E_1,t)
={}&
\int dE_2\,
\mathcal N_a(E_2,t)
\nonumber\\
&\times
\int_{-1}^{1}
\frac{d\cos\theta}{2}\,
v_{\rm M}
\sigma_{h_ah_a\to ss}(\hat s).
\label{eq:hard_hard_depletion_rate}
\end{align}
These definitions ensure consistent
normalization between the depletion of
energetic Higgs particles and the production
of dark matter. In particular,
\begin{equation}
\sum_{a=1}^{4}
\int dE\,
\mathcal N_a(E,t)
\Gamma_{{\rm hh},a}(E,t)
=
2\gamma_{\rm hh}(t).
\label{eq:hard_hard_consistency}
\end{equation}
Hard-hard production depends on the abundance
and energies of the nonthermal Higgs particles:
even a dilute population can reach large
center-of-mass energies.

The primary hard-hard contribution is negligible
for our benchmark in the adopted approximation;
Sec.~\ref{sec:theory-uncertainties} quantifies it
and discusses the omitted secondary particles.

\subsection{Boltzmann evolution and annihilation effects}
\label{subsec:dm_boltzmann}

To describe DM production and annihilation during
reheating, we start from the phase-space
distribution $f_s(p,t)$, which obeys
\begin{equation}
\left(
\frac{\partial}{\partial t}
-Hp\frac{\partial}{\partial p}
\right)f_s(p,t)
=
C_{\rm tt}[f_s]
+C_{\rm ht}[f_s]
+C_{\rm hh}[f_s]
+C_{\rm el}[f_s]
-C_{\rm ann}[f_s],
\label{eq:dm_phase_space_boltzmann}
\end{equation}
where $C_{\rm el}$ denotes number-conserving
elastic scattering and $C_{\rm ann}$ pair
annihilation; the first three terms describe
production. Elastic scattering can redistribute
momenta and facilitate kinetic equilibrium without
changing particle number.

Defining the number density as
\begin{equation}
n_s(t)=
\int\frac{d^3p}{(2\pi)^3}
f_s(p,t),
\label{eq:dm_number_density}
\end{equation}
integration of the phase-space Boltzmann equation
over momentum yields
\begin{equation}
\dot n_s+3Hn_s
=
2\gamma_{\rm tt}
+2\gamma_{\rm ht}
+2\gamma_{\rm hh}
-\mathcal A[f_s],
\label{eq:dm_number_boltzmann}
\end{equation}
where $\mathcal A[f_s]$ denotes the total
number-density depletion rate due to dark
matter annihilations. In the production terms,
we neglect Bose enhancement from the final-state
dark matter particles. This dilute-population
approximation is appropriate at low occupation
numbers but requires additional scrutiny when
the abundance approaches chemical equilibrium.

For a general nonthermal dark matter
distribution, the annihilation depletion
rate can be written as
\begin{align}
\mathcal A[f_s]
={}&
\int\frac{d^3p_1}{(2\pi)^3}
\frac{d^3p_2}{(2\pi)^3}
f_s(p_1,t)f_s(p_2,t)
\nonumber\\
&\times
\sigma_{ss\to{\rm SM}}(\hat s)
v_{\rm M},
\label{eq:dm_annihilation_functional}
\end{align}
where the cross section includes the relevant
Standard Model final states, with the appropriate
symmetry factors.

In the heavy-mass Higgs-portal limit, the
annihilation term simplifies considerably.
Neglecting the masses of the four real Higgs
components and retaining the leading contact
interaction, the relevant processes are
\begin{equation}
ss\longrightarrow h_ah_a,
\qquad a=1,\ldots,4.
\label{eq:dm_annihilation_process}
\end{equation}
Summing over these final states, the cross
section multiplied by the M{\o}ller velocity
takes the form
\begin{equation}
\sigma_{ss\to HH}v_{\rm M}
=
\frac{\lambda_{Hs}^2}{16\pi E_1E_2},
\label{eq:dm_annihilation_energy_dependence}
\end{equation}
where $E_1$ and $E_2$ denote the energies of
the incoming dark matter particles in the
cosmological plasma rest frame.
This expression
retains their relativistic energies without
assuming a thermal momentum distribution.

Substituting into
Eq.~\eqref{eq:dm_annihilation_functional},
the depletion term factorizes as
\begin{equation}
\mathcal A[f_s]=
\frac{\lambda_{Hs}^2}{16\pi}
\left[
\int\frac{d^3p}{(2\pi)^3}
\frac{f_s(p,t)}{E_s(p)}
\right]^2,
\label{eq:dm_annihilation_factorized}
\end{equation}
with
\begin{equation}
E_s(p)=\sqrt{p^2+m_s^2}.
\label{eq:dm_energy_definition}
\end{equation}
The factorized form makes explicit the
dependence of the annihilation rate on
the dark matter momentum distribution.

For nonrelativistic dark matter,
$E_s\simeq m_s$, and the depletion term
reduces to
\begin{equation}
\mathcal A[f_s]\simeq
\frac{\lambda_{Hs}^2}{16\pi m_s^2}
n_s^2.
\label{eq:dm_annihilation_nonrelativistic}
\end{equation}
The corresponding annihilation cross section
is therefore
\begin{equation}
\langle\sigma v\rangle_{\rm NR}
\simeq
\frac{\lambda_{Hs}^2}{16\pi m_s^2}.
\label{eq:dm_annihilation_heavy_limit}
\end{equation}
This agrees with the familiar heavy-mass
limit of the scalar Higgs-portal model
\cite{ClineEtAl2013}. Corrections from
electroweak symmetry breaking, finite
Standard Model masses, and additional
diagrams are neglected at this order.

If the dark matter particles follow a
thermal Maxwell-Boltzmann momentum
distribution, the same contact approximation
gives
\begin{equation}
\langle\sigma v\rangle_T=
\frac{\lambda_{Hs}^2}{16\pi m_s^2}
\left[
\frac{K_1(m_s/T)}
{K_2(m_s/T)}
\right]^2.
\label{eq:dm_thermal_average}
\end{equation}
The corresponding equilibrium number
density is
\begin{equation}
n_s^{\rm eq}(T)=
\frac{m_s^2T}{2\pi^2}
K_2\left(\frac{m_s}{T}\right).
\label{eq:dm_equilibrium_density}
\end{equation}
By detailed balance, the thermal
production source is related to the
equilibrium annihilation rate
\cite{GondoloGelmini1991,ClineEtAl2013},
\begin{equation}
\mathcal C_{\rm tt}(T)=
\langle\sigma v\rangle_T
\left(n_s^{\rm eq}(T)\right)^2,
\label{eq:dm_detailed_balance}
\end{equation}
which reproduces
Eq.~\eqref{eq:thermal_source_exact_MB}.
This agreement provides a consistency
check of the normalization of the thermal
production and annihilation terms.

Although Eq.~\eqref{eq:dm_annihilation_factorized}
factorizes, its evaluation still requires the
DM momentum distribution. A number-density-only
treatment is therefore not automatically closed,
especially for hard-thermal production.
The nonrelativistic limit requires $p\ll m_s$;
alternatively, elastic scattering may establish
kinetic equilibrium, provided momentum relaxation
is fast compared with expansion and the relevant
interaction timescales. Kinetic and chemical
equilibrium need not coincide.

When DM remains far below chemical equilibrium,
with negligible annihilations, production proceeds
through freeze-in \cite{HallEtAl2010}. At larger
couplings, chemical equilibration and subsequent
freeze-out become possible; a nonthermal source can
also produce a quasi-static production-annihilation
balance. These regimes must be distinguished through
the abundance relative to equilibrium, rather than
by the annihilation term alone
(Sec.~\ref{sec:production-regimes}).

We therefore evolve the comoving DM number,
\begin{equation}
N_s(t)=a^3(t)n_s(t).
\label{eq:comoving_dm_number}
\end{equation}
Its evolution follows from
Eq.~\eqref{eq:dm_number_boltzmann},
\begin{equation}
\frac{dN_s}{dt}
=
a^3
\left[
2\gamma_{\rm tt}
+2\gamma_{\rm ht}
+2\gamma_{\rm hh}
-\mathcal A[f_s]
\right].
\label{eq:comoving_dm_boltzmann}
\end{equation}
The comoving entropy of the Standard Model
bath is defined as
\begin{equation}
S(t)=a^3(t)s_{\rm ent}(T),
\label{eq:comoving_sm_entropy}
\end{equation}
where
\begin{equation}
s_{\rm ent}(T)=
\frac{2\pi^2}{45}
g_{*s}(T)T^3.
\label{eq:sm_entropy_density}
\end{equation}
Unlike in an adiabatically expanding
radiation-dominated Universe, the comoving
entropy is not conserved during reheating
because energy continues to be transferred
to the Standard Model bath.

After entropy production ends, the final yield is
\begin{equation}
Y_s^\infty=
\frac{N_s(t_f)}{S(t_f)},
\label{eq:dm_final_yield}
\end{equation}
where $t_f$ is sufficiently late for both
the comoving dark matter number and the
Standard Model comoving entropy to have
reached their asymptotic values.

The present-day relic abundance is then
\begin{equation}
\Omega_s h^2=
2.742\times10^8
\left(\frac{m_s}{\mathrm{GeV}}\right)
Y_s^\infty.
\label{eq:dm_relic_abundance}
\end{equation}
We compare this result with the observed
dark matter abundance,
$\Omega_{\rm DM}h^2\simeq0.12$
\cite{Planck2018Cosmology}.

We next evaluate the sources and annihilations on
the quantum-statistical reheating background.


\section{Numerical analysis and results}
\label{sec:numerical_results}

We apply the framework of Sec.~\ref{sec:dm_production}
to a quantum-statistical seesaw reheating background.
After specifying the benchmark and numerical method,
we examine the temperature history, relic-density
solutions, production regimes, and sensitivity to the
energetic Higgs energy-loss prescription.

\subsection{Benchmark and numerical methodology}
\label{subsec:numerical_methodology}

We first specify the reference benchmark and
then describe the numerical procedure used
to evolve the reheating background and
calculate the dark matter relic abundance.

\subsubsection{Reference benchmark}
\label{subsubsec:reference_benchmark}

For the two-step reheating history of
Sec.~\ref{subsec:temperature_history}, we adopt
\begin{equation}
\begin{aligned}
m_\phi &= 10^6\,\mathrm{GeV},\\
M_N &= 10^3\,\mathrm{GeV},\\
\Gamma_\phi &= 1.79\times10^{-5}\,\mathrm{GeV},\\
\Gamma_N &= 3\times10^{-14}\,\mathrm{GeV}.
\end{aligned}
\label{eq:numerical_benchmark}
\end{equation}
The initial Hubble rate is chosen as
\begin{equation}
H_I=5.59\times10^{-7}\,\mathrm{GeV},
\label{eq:benchmark_initial_hubble}
\end{equation}
with the scale factor normalized to $a_I=1$.

The width in Eq.~\eqref{eq:rhn_decay_width}
corresponds to
$\widetilde m_N\simeq2.3\times10^{-5}\,\mathrm{eV}$.
In a three-RHN seesaw, the reheating RHN may
contribute mainly to the lightest active-neutrino
mass, leaving the remaining two to account for
the observed mass splittings. This is compatible
in principle with the neutrino spectrum, although
we do not perform a complete neutrino-sector fit.

Initially, the energy density is assumed to
reside almost entirely in a nonrelativistic
population of scalar particles, rather than
in a coherently oscillating scalar condensate.
The initial RHN abundance and Standard Model
radiation density are taken to be negligible.

The efficiency of RHN phase-space filling can
be characterized using the parameter introduced
in Sec.~\ref{subsec:pauli_reheating}. With
$\rho_{\phi,I}\simeq3M_P^2H_I^2$ and
$n_{\phi,I}\simeq\rho_{\phi,I}/m_\phi$, we obtain
\begin{equation}
\Xi_I^{\rm fill}\equiv
\frac{2\pi^2\Gamma_\phi n_{\phi,I}}
{H_Ip_\star^3}
\simeq
\frac{6\pi^2\Gamma_\phi M_P^2H_I}
{m_\phi p_\star^3}
\simeq 2.8\times10^4.
\label{eq:benchmark_initial_saturation}
\end{equation}
This large filling parameter indicates that
scalar decays can efficiently fill the initially
empty RHN states; saturation develops subsequently
rather than being imposed at the initial time.
The filling criterion does not establish the
cosmological origin of these initial conditions.
In particular, a conventional quadratic coherent
condensate evolving perturbatively from
$H\sim m_\phi$ does not generically yield this
strongly saturated regime while keeping the
scalar-induced RHN mass contribution small.
One possible alternative is an inflaton coupling
that gives $\phi$ a large positive effective mass
during inflation, suppressing the formation of
an inflationary condensate. Subsequent energy
transfer from the inflaton sector could populate
$\phi$ as particles, which may become nonrelativistic
and dominate the energy density before the
evolution considered here. Establishing such a
prehistory requires a dedicated analysis and
lies beyond the scope of this work.

As in Sec.~\ref{subsec:temperature_history},
we adopt constant effective relativistic
degrees of freedom for the Standard Model bath,
\begin{equation}
g_*=g_{*s}=106.75,
\label{eq:benchmark_degrees_freedom}
\end{equation}
neglecting their temperature dependence across
the electroweak crossover.
For comparison with the momentum-discretized
quantum-statistical treatment, we also use a
reduced occupation-cap prescription with
\begin{equation}
f_{\rm cap}=1.
\label{eq:benchmark_saturation_cap}
\end{equation}
This prescription is used only for comparison;
the principal DM results employ the momentum-resolved
collision operator without an independent $f_{\rm cap}$.

For the dark matter sector, we consider
the real Higgs-portal scalar introduced
in Sec.~\ref{subsec:particle_content},
with reference mass
\begin{equation}
m_s=5\,\mathrm{TeV}.
\label{eq:benchmark_dm_mass}
\end{equation}
This mass lies above $T_{\max}$ and supports both
coupling branches. We examine the mass dependence
below.

To describe the primary energetic Higgs
population, we employ the continuous-energy-loss
prescription of
Sec.~\ref{subsubsec:hard_higgs_evolution},
\begin{equation}
\Gamma_E(E,T)=
\kappa T\sqrt{\frac{T}{E}}.
\label{eq:benchmark_energy_loss}
\end{equation}
Our reference choices are
\begin{equation}
\kappa=10^{-3},
\qquad
E_{\rm match}=2T.
\label{eq:benchmark_hard_parameters}
\end{equation}
These parameters specify the reduced thermalization
model rather than a microscopically calculated SM
cascade. We vary $\kappa$ in
Sec.~\ref{sec:kappa-dependence}.

\subsubsection{Numerical evolution}
\label{subsubsec:numerical_evolution}

We follow the coupled cosmological and kinetic
evolution using the logarithmic scale-factor
variable
\begin{equation}
x\equiv\ln\left(\frac{a}{a_I}\right).
\label{eq:numerical_time_variable}
\end{equation}

Energy-density evolution alone cannot resolve
Pauli blocking or the spectrum of injected
Higgs particles. We therefore evolve the scalar
and RHN distributions in comoving momentum
$q=ap$, retaining the momentum dependence of
the $\phi\leftrightarrow NN$ collision terms,
including inverse reactions, and the RHN decay
factor $M_N/E_N$. The distributions are coupled
to the energy densities through
Eq.~\eqref{eq:friedmann_reheating}; the bath
temperature follows from
Eqs.~\eqref{eq:radiation_temperature} and
\eqref{eq:thermalization_approximation}.
The occupation-cap approximation is used only
for comparison.
The main relic-abundance results use
$\Delta x=x_{i+1}-x_i=0.00125$.
Convergence and consistency checks appear in
Appendix~\ref{app:numerical_convergence}.

The maximum radiation temperature is
extracted directly from the evolution,
\begin{equation}
T_{\max}=\max_x T(x).
\label{eq:numerical_tmax_definition}
\end{equation}
We define $T_{\rm rh}$ at the onset of
radiation domination, when
\begin{equation}
\frac{\rho_R}{\rho_\phi+\rho_N+\rho_R}
=\frac{1}{2}.
\label{eq:numerical_reheating_condition}
\end{equation}
When the scalar becomes negligible, this reduces
to Eq.~\eqref{eq:reheating_equality}. We evolve
beyond this transition until the comoving DM
number and entropy approach their asymptotic
values.

\subsubsection{Numerical calculation of the dark matter abundance}
\label{subsubsec:numerical_dm_abundance}

For each cosmological background, the
thermal dark matter source is computed
from Eq.~\eqref{eq:thermal_source_exact_MB}.
The primary hard-thermal contribution
combines the Higgs injection spectrum
\eqref{eq:higgs_injection_spectrum}
with the quasi-stationary energy-loss
treatment of
Sec.~\ref{subsubsec:hard_higgs_evolution}.

The baseline omits hard-hard collisions and
secondary cascades. We check the primary
hard-hard contribution separately in
Sec.~\ref{sec:theory-uncertainties}.

We evolve the comoving dark matter
particle number,
\begin{equation}
N_s=a^3n_s,
\label{eq:numerical_comoving_abundance}
\end{equation}
according to the reduced number-density
equation
\begin{equation}
\frac{dN_s}{dx}
=
\lambda_{Hs}^2
\left[
A_{\rm th}(x)
+\frac{A_{\rm ht}(x)}{\kappa}
-B(x)N_s^2
\right].
\label{eq:numerical_abundance_equation}
\end{equation}
Here, $A_{\rm th}$ and $A_{\rm ht}$ are the
thermal and primary hard-thermal source
coefficients, $B$ describes annihilations,
and the common coupling factor is explicit.
The source coefficients scale with $a^3/H$,
while $B$ contains $1/(Ha^3)$; the
$\kappa^{-1}$ dependence follows from the
quasi-stationary Higgs spectrum. With the
Maxwell-Boltzmann annihilation average,
the coefficient $B$ is
\begin{equation}
B(x)=
\frac{1}{16\pi m_s^2 H(x)a^3(x)}
\left[
\frac{K_1(m_s/T(x))}
{K_2(m_s/T(x))}
\right]^2.
\label{eq:numerical_annihilation_coefficient}
\end{equation}
It preserves thermal detailed balance; its use for
DM injected through hard-thermal scatterings is a
separate kinetic assumption, since the DM momentum
distribution is not evolved.

To retain the nonlinear annihilation
term, the source and annihilation
coefficients are held constant within
each numerical interval, and the
resulting Riccati equation is integrated
analytically over that interval.

Once the comoving dark matter number
and the comoving Standard Model entropy
have reached their asymptotic values,
we determine the final yield,
\begin{equation}
Y_s^\infty=
\frac{N_s(a_f)}{S(a_f)},
\label{eq:numerical_final_yield}
\end{equation}
and the present-day relic abundance,
\begin{equation}
\Omega_s h^2=
2.742\times10^8
\left(\frac{m_s}{\mathrm{GeV}}\right)
Y_s^\infty.
\label{eq:numerical_relic_abundance}
\end{equation}
We solve for the couplings that reproduce the observed
relic abundance, $\Omega_s h^2\simeq0.12$, in both
the mass and energy-loss scans.

To characterize the production regimes,
we monitor the departure from chemical
equilibrium through
\begin{equation}
R_{\rm abund}(x)=
\frac{n_s(x)}{n_s^{\rm eq}(T(x))},
\label{eq:numerical_abundance_ratio}
\end{equation}
and the ratio of the equilibrium annihilation
rate to the Hubble expansion rate,
\begin{equation}
R_{\rm chem}(x)=
\frac{
n_s^{\rm eq}(T(x))
\langle\sigma v\rangle_T
}{H(x)}.
\label{eq:numerical_chemical_ratio}
\end{equation}
These diagnostics distinguish production-dominated
and chemically equilibrating regimes within the
adopted number-density closure
(Sec.~\ref{sec:production-regimes}).

\subsection{Quantum-statistical reheating background}
\label{sec:quantum-background}

We first examine the reheating background
obtained by solving the momentum-dependent
kinetic equations, including
$\phi\leftrightarrow NN$ collisions,
Pauli blocking, RHN decays, and
cosmological redshifting.

The initial nonrelativistic scalar population
has momentum width $0.01m_\phi$, and RHN
occupations satisfy $0\leq f_N\leq1$.
Discretization tests are given in
Appendix~\ref{app:numerical_convergence}.

Figure~\ref{fig:temperature-evolution}
shows the resulting radiation temperature
as a function of the scale factor.
The plasma initially heats as RHN decays
transfer energy to Standard Model particles,
before cooling as the expansion proceeds
and the net energy injection becomes less
important. This heating-and-cooling behavior
is characteristic of the Pauli-blocked
reheating regime discussed in
Ref.~\cite{BernalFong2026}, although the
numerical curve is not used here to
extract an asymptotic heating exponent.

\vspace{0.3cm}

\begin{figure}[!htbp]
\centering
\includegraphics[width=0.65\textwidth]
{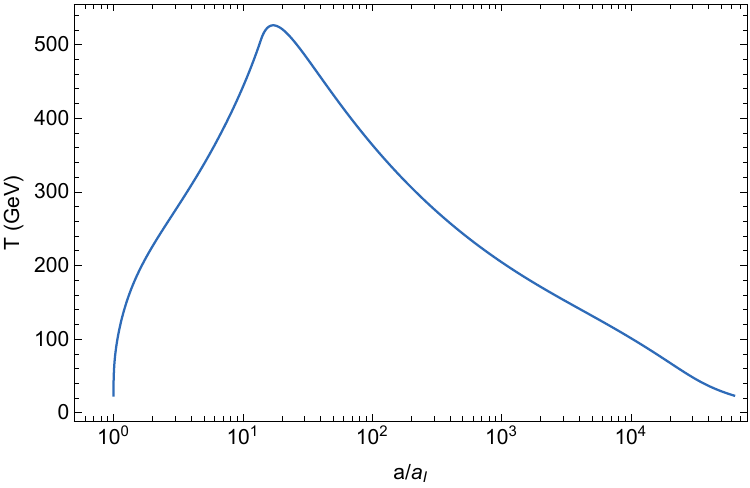}
\caption{
Evolution of the Standard Model radiation
temperature as a function of the normalized
scale factor $a/a_I$ for the reference
quantum-statistical reheating benchmark.
The temperature initially increases,
reaching $T_{\max}\simeq526\,\mathrm{GeV}$,
before decreasing as the Universe expands.
}
\label{fig:temperature-evolution}
\end{figure}

The refined background gives
$T_{\max}\simeq526.0\,\mathrm{GeV}$ and
$T_{\rm rh}\simeq87.7\,\mathrm{GeV}$.
For the same benchmark, the analytical estimates
of Eqs.~\eqref{eq:maximum_temperature} and
\eqref{eq:reheating_temperature} give
$T_{\max}\simeq513.5\,\mathrm{GeV}$ and
$T_{\rm rh}\simeq92.4\,\mathrm{GeV}$,
respectively, agreeing with the numerical values
at the few-percent level, as expected from their
limiting assumptions. The separation of the two
temperature scales matters because thermal
production is concentrated near $T_{\max}$,
whereas the relic abundance also reflects later
entropy injection.

For comparison, the reduced occupation-cap
treatment gives
$T_{\max}\simeq527.5\,\mathrm{GeV}$
and $T_{\rm rh}\simeq87.6\,\mathrm{GeV}$.
The agreement in these characteristic
temperatures is encouraging, but does
not imply that the two descriptions
produce identical RHN momentum
distributions. The dark matter results
below use the refined momentum-resolved
background.


\subsection{Impact of the reheating temperature history}
\label{sec:impact-pauli}

The relic abundance depends on the full reheating
history, not only $T_{\max}$ and $T_{\rm rh}$.
Neglecting annihilations and nonthermal sources,
Eq.~\eqref{eq:thermal_source_exact_MB} gives
\begin{equation}
Y_s^{\rm tt,FI}
=
\frac{\lambda_{Hs}^{2}m_s^2}{64\pi^5 S_f}
\int_{x_I}^{x_f}dx\,
\frac{a^3(x)T^2(x)}{H(x)}
K_1^2\left(\frac{m_s}{T(x)}\right).
\label{eq:thermal-history-yield}
\end{equation}
Here $S_f$ is the final comoving SM entropy.
The integral shows that histories with the same
$T_{\max}$ need not yield the same abundance:
expansion, production duration, and subsequent
entropy injection also matter.

From the asymptotic thermal source in
Eq.~\eqref{eq:thermal_source_asymptotic},
the logarithmic temperature sensitivity is
\begin{equation}
\frac{d\ln\mathcal C_{\rm tt}}{d\ln T}
\simeq
3+\frac{2m_s}{T}.
\label{eq:thermal-source-sensitivity}
\end{equation}
For $m_s=5\,\mathrm{TeV}$ and
$T=T_{\max}\simeq526.0\,\mathrm{GeV}$,
this quantity is approximately $22.0$,
illustrating the importance of accurately
resolving the hottest stage of reheating.

The quantum-statistical background includes the
effects of Pauli blocking on RHN injection and
the temperature history. Without a matched
unblocked calculation, however, we cannot
isolate the quantitative effect of Pauli blocking
itself.

\subsection{Dark matter relic abundance}
\label{sec:relic-abundance}

We now determine the relic abundance
for the reference mass
$m_s=5\,\mathrm{TeV}$, comparing
thermal production alone with the
combined thermal and primary hard-thermal
sources. Both calculations use the same
quantum-statistical reheating background
and annihilation prescription.

At small portal couplings, annihilations
are negligible and the final abundance
increases approximately as
$\lambda_{Hs}^2$. At larger couplings,
annihilations become more efficient,
leading to a decrease in the final
relic abundance. The resulting
nonmonotonic dependence on $\lambda_{Hs}$
allows the observed abundance to be
reproduced on either side of the maximum.

\begin{figure}[!htbp]
\centering
\includegraphics[width=0.55\linewidth]
{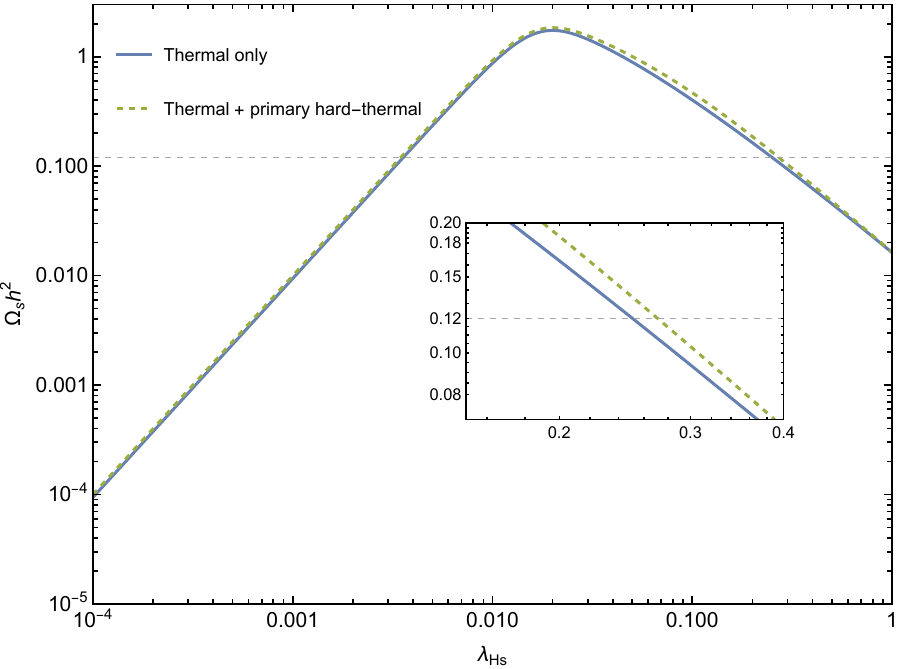}
\caption{
Dark matter relic abundance as a function
of the Higgs-portal coupling
$\lambda_{Hs}$ for $m_s=5\,\mathrm{TeV}$.
The blue solid curve includes thermal
production only, while the green dashed
curve also includes primary hard-thermal
production with $\kappa=10^{-3}$ and
$E_{\rm match}=2T$.
The horizontal gray dashed line indicates
$\Omega_{\rm DM}h^2\simeq0.12$.
The inset enlarges the high-coupling
region on logarithmic axes.
}
\label{fig:relic-abundance}
\end{figure}

For thermal production alone, the
two solutions are
$\lambda_{Hs}^{\rm low}\simeq0.00359$
and $\lambda_{Hs}^{\rm high}\simeq0.250$.
Including primary hard-thermal production
with $\kappa=10^{-3}$ and
$E_{\rm match}=2T$ gives
$\lambda_{Hs}^{\rm low}\simeq0.00348$
and $\lambda_{Hs}^{\rm high}\simeq0.270$.
The results are summarized in
Table~\ref{tab:relic-couplings}
and illustrated in
Fig.~\ref{fig:relic-abundance}.

\vspace{0.5cm}

\begin{table}[!htbp]
\centering
\begin{tabular}{lcc}
\hline
Production prescription
& $\lambda_{Hs}^{\rm low}$
& $\lambda_{Hs}^{\rm high}$ \\
\hline
Thermal only
& $0.00359$ & $0.250$ \\
Thermal + primary hard-thermal
& $0.00348$ & $0.270$ \\
\hline
\end{tabular}
\caption{
Higgs-portal couplings reproducing
the observed dark matter relic abundance
for $m_s=5\,\mathrm{TeV}$.
Both calculations employ Maxwell-Boltzmann
statistics for thermal production.
The second row includes primary
hard-thermal production with
$\kappa=10^{-3}$ and
$E_{\rm match}=2T$.
}
\label{tab:relic-couplings}
\end{table}

The additional hard-thermal source shifts the
low-coupling solution downwards and the
high-coupling solution upwards. On the rising
branch, less coupling is needed for production;
on the descending branch, stronger annihilations
compensate for the extra source.

The thermal-only contribution is based on the
Boltzmann-suppressed Higgs-portal production mechanism
studied in
Refs.~\cite{CosmeCostaLebedevPRD2024,CosmeCostaLebedev2024}.
The present calculation extends this framework by
considering a reheating history determined by the
momentum-dependent evolution of Pauli-blocked RHNs
and by including primary hard-thermal production
from energetic Higgs particles injected in RHN decays.
The comparison between thermal-only and combined
production therefore isolates the effect of the
additional source within the same quantum-statistical
reheating background, rather than providing a direct
numerical comparison with the cosmologies considered
in those earlier works.

We examine the two production histories below;
the numerical stability of the coupling solutions
is assessed in Appendix~\ref{app:numerical_convergence}.

\subsection{Different production regimes}
\label{sec:production-regimes}

The two branches have distinct chemical histories:
the low-coupling solution undergoes freeze-in,
whereas the high-coupling abundance approaches
equilibrium near $T_{\max}$ before departing during
cooling. We examine both at $m_s=5\,\mathrm{TeV}$
and $\kappa=10^{-3}$ with the combined source.

\begin{figure}[!htbp]
\centering
\includegraphics[width=0.49\textwidth]
{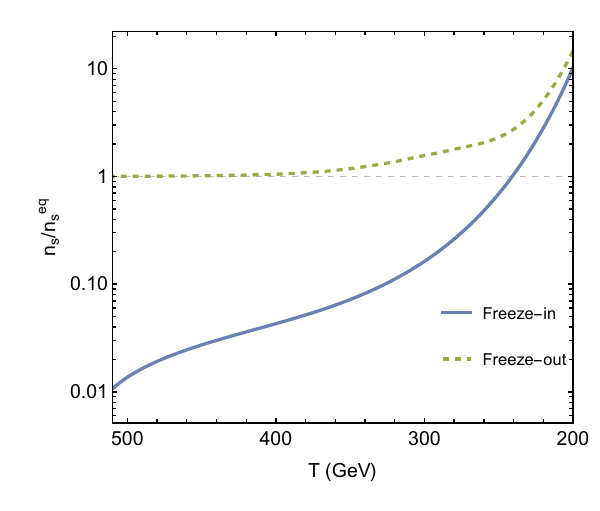}
\hfill
\includegraphics[width=0.49\textwidth]
{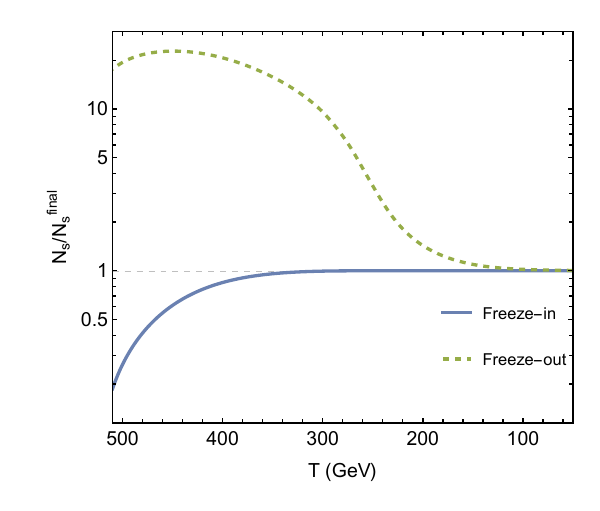}
\caption{
Chemical evolution of scalar dark matter for the
low-coupling (freeze-in) and high-coupling (freeze-out)
solutions, with $m_s=5\,\mathrm{TeV}$ and
$\kappa=10^{-3}$.
The solid blue and dashed green curves correspond to
$\lambda_{Hs}\simeq 3.48\times 10^{-3}$ and
$\lambda_{Hs}\simeq 0.270$, respectively.
The left panel shows the ratio $n_s/n_s^{\rm eq}$,
while the right panel shows the comoving particle
number $N_s=a^3n_s$, normalized to its final value.
Both panels follow the cooling stage, with temperature
decreasing from left to right.
The horizontal gray dashed lines indicate unity.
}
\label{fig:chemical-evolution}
\end{figure}

Figure~\ref{fig:chemical-evolution} compares the
chemical evolution of the low-coupling (freeze-in)
and high-coupling (freeze-out) solutions through
the ratio $n_s/n_s^{\rm eq}$ and the comoving
particle number $N_s=a^3n_s$, normalized to
its final value.
For the high-coupling branch, the dark matter abundance
remains close to chemical equilibrium near the maximum
temperature, with $n_s/n_s^{\rm eq}\simeq 1.005$ at
$T\simeq 500\,\mathrm{GeV}$. This ratio increases to
approximately $1.05$, $1.56$, and $2.31$ at
$T\simeq 400$, $300$, and $250\,\mathrm{GeV}$,
respectively, indicating a progressive departure
from chemical equilibrium. By contrast, the
low-coupling solution remains far below equilibrium
at high temperatures, consistently with freeze-in
production. At lower temperatures its ratio to the
equilibrium density can exceed unity because
$n_s^{\rm eq}$ decreases exponentially, not because
chemical equilibrium was established.

The comoving number $N_s$ approaches its final
value on the freeze-in branch.
On the high-coupling branch it reaches
$N_s^{\max}/N_s^{\rm final}\simeq22.8$
before annihilations reduce it to the final value.

The equilibrium annihilation-rate ratio
$R_{\rm chem}$, evaluated on the refined
reheating background, is approximately
$0.0287$ and $173$ for the low- and
high-coupling branches, respectively, near
$T_{\max}$. On the high-coupling branch,
$R_{\rm chem}$ decreases during cooling,
crossing unity at $T\simeq248\,\mathrm{GeV}$.
This behavior supports chemical decoupling
during reheating, although ongoing entropy
production prevents an unambiguous
identification of the freeze-out temperature.

Elastic scattering against thermal Higgs particles
may also facilitate kinetic equilibration.
In the nonrelativistic approximation,
we estimate the momentum-relaxation rate as
\begin{equation}
\Gamma_{\rm mom}\sim
\frac{T}{m_s}\,
n_h\frac{\lambda_{Hs}^2}{16\pi m_s^2},
\qquad
n_h\simeq\frac{4\zeta(3)}{\pi^2}T^3.
\end{equation}
For the reference high-coupling regime,
this estimate exceeds both the Hubble
rate and the equilibrium chemical-rate
scale during cooling.

These diagnostics support freeze-out during reheating
on the high-coupling branch within the number-density
closure. A momentum-resolved DM calculation would be
needed to test its quantitative accuracy.

As an additional consistency check of the low-coupling
branch, we repeated the relic-abundance calculation
with the annihilation coefficient $B$ set to zero,
keeping the production sources and cosmological
background unchanged.
Defining the relative coupling shift as
$\lambda_{Hs}^{\rm low}/\lambda_{Hs}^{B=0}-1$,
we obtain approximately $0.059\%$, $1.45\%$,
and $5.18\%$ at $m_s=5$, $7$, and
$10\,\mathrm{TeV}$, respectively, for the combined
thermal and primary hard-thermal production.
These results support a freeze-in-dominated
interpretation of the low-coupling branch within
the adopted number-density description, although
annihilation effects become increasingly relevant
at larger masses.

\subsection{Dependence on the energy-loss prescription}
\label{sec:kappa-dependence}

We now vary the reference energy-loss coefficient
$\kappa=10^{-3}$. In the quasi-stationary limit,
the primary hard-thermal source scales as
$\kappa^{-1}$. Throughout this comparison the
background and annihilation prescription are fixed.

\begin{figure}[!htbp]
\centering
\includegraphics[width=0.65\textwidth]
{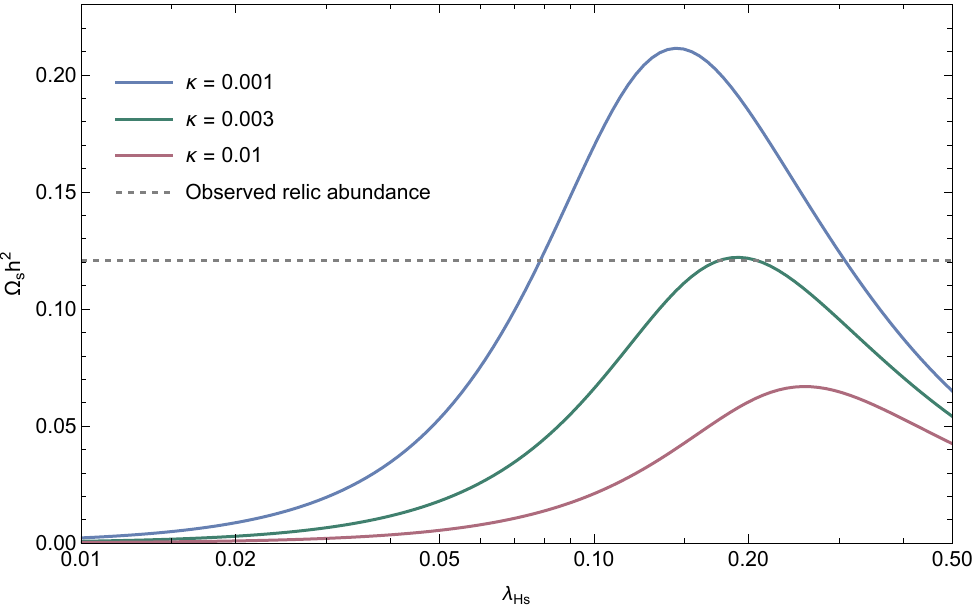}
\caption{
Dark matter relic abundance as a
function of $\lambda_{Hs}$ for
$m_s=10\,\mathrm{TeV}$ and three
values of $\kappa$.
The calculation includes thermal
and primary hard-thermal production,
together with pair annihilations,
in the reference reheating background.
The horizontal dashed line indicates
the observed abundance.
}
\label{fig:kappa-dependence}
\end{figure}

Figure~\ref{fig:kappa-dependence}
shows the relic abundance at
$m_s=10\,\mathrm{TeV}$ for three
values of $\kappa$. For
$\kappa=10^{-3}$, the observed
abundance is reproduced at
$\lambda_{Hs}\simeq0.079$ and $0.309$.
Increasing $\kappa$ to
$3\times10^{-3}$ shifts the
solutions to approximately
$0.176$ and $0.207$.
For $\kappa=10^{-2}$, the maximum
abundance falls to approximately
$\Omega_s h^2\simeq0.067$, below
the observed value, and no solution
is found within the investigated
coupling range.

The transition between the existence
and absence of relic-density solutions
occurs when the maximum abundance
reaches the observed value.
Numerically, we find
$0.00305<\kappa_{\rm crit}<0.00310$
at $m_s=10\,\mathrm{TeV}$.

This behavior can be understood from
the reduced abundance equation
\eqref{eq:numerical_abundance_equation}.
Introducing
\begin{equation}
\widetilde N_s=\sqrt{\kappa}\,N_s,
\qquad
\widetilde\lambda_{Hs}
=
\frac{\lambda_{Hs}}{\kappa^{1/4}},
\end{equation}
gives
\begin{equation}
\frac{d\widetilde N_s}{dx}
=
\widetilde\lambda_{Hs}^{\,2}
\left[
A_{\rm ht}(x)
+\kappa A_{\rm th}(x)
-B(x)\widetilde N_s^2
\right].
\label{eq:kappa_rescaled_evolution}
\end{equation}
When thermal production is negligible,
the explicit dependence on $\kappa$
disappears from the rescaled equation,
leading to
\begin{equation}
\Omega_s h^2(\lambda_{Hs},\kappa)
\simeq
\kappa^{-1/2}
F\left(
\frac{\lambda_{Hs}}{\kappa^{1/4}}
\right),
\label{eq:kappa_scaling}
\end{equation}
where $F$ is independent of $\kappa$
at fixed dark matter mass and
cosmological background. Consequently,
\begin{equation}
(\Omega_s h^2)_{\max}
\propto\kappa^{-1/2},
\qquad
\lambda_{Hs}^{\rm peak}
\propto\kappa^{1/4}.
\label{eq:kappa_peak_scaling}
\end{equation}

At $m_s=10\,\mathrm{TeV}$, the numerical
results closely follow these relations.
The rescaled maxima,
$\sqrt{\kappa}(\Omega_s h^2)_{\max}$,
agree within approximately $0.02\%$,
while the rescaled abundance curves
differ by at most $0.05\%$ over the
common interval
$0.35\leq
\lambda_{Hs}/\kappa^{1/4}
\leq1.30$.
At $\kappa=10^{-3}$, the numerically
determined maximum is
$(\Omega_s h^2)_{\max}\simeq0.2113$.
Using this value and the relic-density target
adopted in the numerical scans, the scaling
relation gives
$\kappa_{\rm crit}\simeq3.07\times10^{-3}$,
consistent with the numerically determined interval.

The critical value depends on the phenomenological
LPM-motivated energy-loss model
\cite{HarigayaMukaida2014,DreesNajjari2021,
DreesNajjari2023}; the scaling itself follows from
the reduced equation when thermal production is
subdominant. Neither fixes $\kappa$ microscopically.

\section{Phenomenological implications}
\label{sec:phenomenology}

We examine direct-detection prospects for the
relic-density solutions and the theoretical
uncertainties affecting their predictions.

\subsection{Direct-detection constraints and prospects}
\label{sec:direct-detection}

In the minimal real-scalar Higgs-portal model,
dark matter scatters elastically off nucleons
through Higgs exchange. At leading order
and zero momentum transfer, the spin-independent
cross section per nucleon is
\begin{equation}
\sigma_{\rm SI}=
\frac{\lambda_{Hs}^{2}f_n^2\mu_{sn}^{2}m_n^2}
{4\pi m_h^4m_s^2},
\qquad
\mu_{sn}=\frac{m_sm_n}{m_s+m_n},
\label{eq:si-nucleon}
\end{equation}
where $m_n$ is the nucleon mass,
$\mu_{sn}$ is the reduced mass, and
$f_n$ parametrizes the scalar nucleon
matrix element. The nucleon mass $m_n$
is distinct from the RHN mass $M_N$.

For the reference benchmark
$m_s=5\,\mathrm{TeV}$, we take
$m_h=125.1\,\mathrm{GeV}$,
$m_n=0.939\,\mathrm{GeV}$, and $f_n=0.30$.
The coupling solutions of
Sec.~\ref{sec:relic-abundance}
give the cross sections in
Table~\ref{tab:direct-detection-benchmark}. 

\vspace{0.5cm}

\begin{table}[!htbp]
\centering
\begin{tabular}{lcc}
\hline
Production prescription
& $\sigma_{\rm SI}^{\rm low}\;[\mathrm{cm}^2]$
& $\sigma_{\rm SI}^{\rm high}\;[\mathrm{cm}^2]$ \\
\hline
Thermal only
& $4.55\times10^{-51}$ & $2.21\times10^{-47}$ \\
Thermal + primary hard-thermal
& $4.30\times10^{-51}$ & $2.59\times10^{-47}$ \\
\hline
\end{tabular}
\caption{
Predicted spin-independent dark matter-nucleon
cross sections for the two relic-density
solutions at $m_s=5\,\mathrm{TeV}$, with
$f_n=0.30$. The calculation uses the
quantum-statistical reheating background
with $\Delta x=0.00125$.
The primary hard-thermal contribution
is evaluated with $\kappa=10^{-3}$,
$E_{\rm match}=2T$, and Maxwell-Boltzmann
statistics for the thermal Higgs targets.
}
\label{tab:direct-detection-benchmark}
\end{table}

At the reference benchmark, the low-coupling
solutions predict cross sections of order
$10^{-51}\,\mathrm{cm}^2$, far below the
experimental sensitivities considered here.
The high-coupling solutions instead
yield potentially testable rates.
Since $\sigma_{\rm SI}\propto\lambda_{Hs}^2$
at fixed $m_s$, including primary
hard-thermal production increases the
high-coupling prediction by approximately
$16.8\%$ for the reference benchmark,
computed from the unrounded cross sections.

\begin{figure}[!htbp]
\centering
\includegraphics[width=0.95\textwidth]
{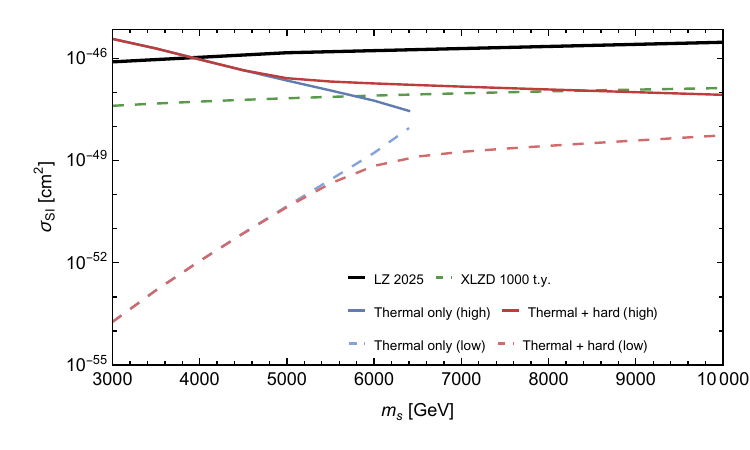}
\caption{
Spin-independent scalar dark matter-nucleon scattering
cross section as a function of the dark matter mass $m_s$.
The black curve represents the observed LZ 2025 exclusion
limit at 90\% confidence level, while the green dashed
curve indicates the projected XLZD exclusion sensitivity
for an exposure of 1000 tonne-years at 90\% confidence
level, obtained by approximate digitization of the
published projection.
Blue curves correspond to thermal production only,
while red curves include both thermal production and
the primary hard-thermal contribution.
Solid lines denote the high-coupling branch,
which exhibits freeze-out at the reference
benchmark within the adopted kinetic description,
whereas dashed lines denote the low-coupling branch,
which is freeze-in-dominated at the tested masses
for combined thermal and hard-thermal production.
All theoretical curves correspond to portal couplings
reproducing the observed dark matter relic abundance.
The thermal-only curves terminate at the largest masses
for which the numerical scan identified relic-density
solutions, without extrapolation.
}
\label{fig:direct-detection}
\end{figure}

To examine the mass dependence, we
determine both the low- and high-coupling
relic-density solutions over
$3\,\mathrm{TeV}\leq m_s\leq10\,\mathrm{TeV}$,
using the same cosmological background
and annihilation prescription.
Figure~\ref{fig:direct-detection}
compares the resulting cross sections
with the observed LZ exclusion limit
\cite{LZ2025} and the projected XLZD
sensitivity for an exposure of
1000 tonne-years \cite{XLZD2025}.
Both experimental curves refer to
90\% confidence-level exclusion,
with the XLZD projection representing
a median expected sensitivity.
At a given dark matter mass, the low- and
high-coupling branches correspond to two distinct
values of the Higgs-portal coupling that reproduce
the same observed relic abundance.
They therefore represent alternative realizations
within the same reheating background, rather than
simultaneous production regimes at a single
parameter point.

The difference between the thermal-only and
combined production prescriptions grows with $m_s$. Without energetic Higgs
production, the Boltzmann suppression of
thermal collisions lowers the maximum relic
abundance until the two coupling solutions
cease to exist.
For the reference background,
the maximum thermal-only abundance
is approximately $0.138$ at
$m_s=6.4\,\mathrm{TeV}$, but falls
to $0.115$ at $6.5\,\mathrm{TeV}$.
The corresponding disappearance
of relic-density solutions is therefore
located between these masses within
the adopted kinetic description. 
This does not imply that thermal production
vanishes at higher masses. Rather, the
maximum relic abundance attainable through
thermal production alone falls below the
observed value, even when the portal coupling
is varied.

Energetic Higgs scatterings can evade this
thermal suppression. For $\kappa=10^{-3}$,
solutions persist up to $m_s=10\,\mathrm{TeV}$,
the largest mass examined, not a physical upper
bound. Their mass reach depends on the loss rate:
at $\kappa=10^{-2}$ a separate scan finds two
solutions at $m_s=7.0\,\mathrm{TeV}$, with
$\lambda_{Hs}\simeq0.109$ and $0.167$,
whereas the maximum abundance is approximately
$0.119$ at $m_s=7.2\,\mathrm{TeV}$, below the
observed value.

At $m_s=5\,\mathrm{TeV}$, both
high-coupling predictions in
Table~\ref{tab:direct-detection-benchmark}
lie below the observed LZ upper limit,
approximately
$1.4\times10^{-46}\,\mathrm{cm}^2$,
but above the projected XLZD
90\% CL exclusion sensitivity,
approximately
$6.7\times10^{-48}\,\mathrm{cm}^2$.
These experimental values are approximate
readings of the corresponding curves.
The high-coupling benchmark is therefore
allowed by the LZ constraint considered
here and potentially testable by XLZD.
The comparison is mass dependent:
parts of the theoretical curves at
lower masses are already excluded,
whereas the projected XLZD sensitivity
does not cover the entire interval.

At the reference mass, the thermal-only
high-coupling solution also lies within
the projected XLZD exclusion sensitivity.
Thus, the potential testability of the
high-coupling branch at $m_s=5\,\mathrm{TeV}$
does not rely on primary hard-thermal
production, although this contribution
modifies the predicted cross section.

The phenomenological relevance of the high-coupling
branch is particularly noteworthy, since the
reference benchmark exhibits chemical equilibration
followed by freeze-out during reheating within
the adopted number-density description.

The low-coupling curves shown in
Fig.~\ref{fig:direct-detection} remain well
below the projected XLZD sensitivity
throughout the investigated mass range.
The comparison assumes that the scalar constitutes
the observed DM abundance and the corresponding
local density; the predicted cross sections also
scale as $f_n^2$.

For the $5\,\mathrm{TeV}$ high-coupling benchmark,
Eq.~\eqref{eq:dm_annihilation_heavy_limit} gives
a present-day nonrelativistic annihilation rate of
$\langle\sigma v\rangle_{\rm NR}\simeq
6.8\times10^{-28}\,\mathrm{cm^3\,s^{-1}}$.
This is below representative multi-TeV limits
from gamma-ray searches of dwarf spheroidal
galaxies \cite{AbdollahiEtAl2026}; a detailed,
channel-dependent indirect-detection analysis
is beyond the scope of the present study.

A future direct-detection signal
compatible with the high-coupling branch
would constrain the Higgs-portal
interaction, but would not uniquely
determine the production history.
In particular, it would not by itself
establish Pauli-blocked reheating.

\subsection{Theoretical uncertainties and robustness}
\label{sec:theory-uncertainties}

Numerical errors and physical approximations
must be distinguished. Appendix~\ref{app:numerical_convergence}
and the small root-finding residuals support
stability of the background and relic-density
solutions, without establishing full convergence
of all momentum distributions and collision integrals.

For the reference benchmark,
replacing Maxwell-Boltzmann statistics
with Bose-Einstein statistics for the
thermal Higgs targets, while keeping
the background and primary energetic
Higgs spectrum fixed, changes the
low-coupling solution by approximately
$-0.12\%$ and the high-coupling
solution by less than $0.001\%$.
This correction is negligible at
the precision considered here.

The quasi-stationary treatment of
energetic Higgs particles is supported
by the separation of energy-loss
and cosmological timescales.
At $T\simeq T_{\max}$, the cooling
time from $E=500\,\mathrm{TeV}$
to $E_{\rm match}=2T$ satisfies
$H\tau_{\rm loss}\simeq6.8\times10^{-7}$
for $\kappa=10^{-3}$.
A complementary diagnostic of the
temporal variation of the cumulative
injection spectrum above
$100\,\mathrm{TeV}$ gives a
source-weighted average of
approximately $7.0\times10^{-6}$
and a maximum of $1.8\times10^{-2}$.
These results support the approximation
in the tested regions, without
establishing its validity over the
entire spectrum.

The depletion of energetic Higgs particles through
primary hard-thermal dark matter production can
also be bounded analytically. Using the
Maxwell-Boltzmann approximation for the thermal
Higgs distribution and the contact cross section,
we obtain
\begin{equation}
\frac{\Gamma_{{\rm ht},a}(E,T)}
{\Gamma_E(E,T)}
\leq
\frac{\lambda_{Hs}^2}{128\pi^3\kappa}
\sqrt{\frac{T}{E}}\,(1+z)e^{-z}
\leq
\frac{\lambda_{Hs}^2}{64e\pi^3\kappa}
\frac{T}{m_s},
\qquad
z=\frac{m_s^2}{ET}.
\label{eq:hard_thermal_depletion_bound}
\end{equation}
For the $5\,\mathrm{TeV}$ high-coupling benchmark,
with $\lambda_{Hs}\simeq0.270$ and
$\kappa=10^{-3}$, this ratio is smaller than
$1.5\times10^{-3}$ for $T\leq T_{\max}$.
Thus, depletion through primary hard-thermal
scatterings is negligible compared with energy
loss within the adopted prescription.
This bound does not constrain secondary-particle
cascades or primary hard-hard depletion.

Using the quasi-stationary primary Higgs spectrum,
we also find
$\rho_H^{\rm nt}/\rho_R<3.0\times10^{-4}$
for $T\geq160\,\mathrm{GeV}$.
In the same temperature range, the primary
hard-hard depletion rate satisfies the
pointwise upper bound
$\Gamma_{{\rm hh},a}/\Gamma_E<6\times10^{-7}$,
within the adopted matching prescription.
These results support the neglect of the
backreaction and depletion of the primary
energetic Higgs population in the temperature
range relevant for the reference dark matter
calculation. They do not establish the
corresponding energy-density hierarchy during
the initial low-temperature heating stage,
nor do they constrain secondary-particle effects.

The more important uncertainty is the thermalization
of energetic decay products. We retain their
momentum-dependent primary Higgs injection but
replace the SM cascade by continuous energy loss
(Sec.~\ref{subsubsec:hard_higgs_evolution}).
Medium-induced splittings can redistribute energy
among different Standard Model particle species
and modify their nonthermal spectra
\cite{MukaidaYamada2022}.
These processes may deplete the primary energetic
Higgs population while generating additional
secondary Higgs particles. Consequently, the
primary hard-thermal result is neither a rigorous
upper nor a lower bound on the full cascade.

For the reference benchmark, the primary hard-hard
channel, omitted from the baseline, has an integrated
source ratio
\begin{equation}
\frac{\int dt\,a^3\mathcal C_{\rm hh}}
{\int dt\,a^3\mathcal C_{\rm ht}}
\simeq 4.15\times10^{-8}.
\end{equation}
Increasing the energy resolution from
64 to 128 intervals changes this ratio
by approximately $0.18\%$.
Primary hard-hard production is thus
negligible within the adopted description,
although this test does not constrain
secondary-particle contributions.
The dependence on the matching energy
is modest over the investigated range,
whereas the sensitivity to $\kappa$
is more significant, as shown in
Sec.~\ref{sec:kappa-dependence}.

The DM number-density equation is solved
using a Maxwell-Boltzmann thermal average
for the annihilation term
(Sec.~\ref{subsubsec:numerical_dm_abundance}).
Although the relaxation-rate estimates of
Sec.~\ref{sec:production-regimes} are favorable,
they do not establish kinetic equilibrium for
dark matter produced through hard-thermal
scatterings. Consequently, the high-coupling
predictions remain conditional on the assumed
DM momentum distribution.

For the SM plasma, we adopt constant
relativistic degrees of freedom,
$g_*=g_{*s}=106.75$, and describe
Higgs-mediated production in the
electroweak-symmetric approximation.
Suppressing thermal and primary
hard-thermal production below
$T_{\rm EW}\simeq160\,\mathrm{GeV}$
changes the final relic abundance
by less than $3\times10^{-6}\%$
for either coupling solution at
the reference benchmark.
In the heavy-dark-matter limit,
the Goldstone boson equivalence theorem
relates the leading annihilation
channels in the broken phase to their
symmetric-phase counterparts.
Finite electroweak masses,
subleading channels, and the
temperature dependence of the
relativistic degrees of freedom
remain neglected.

Finally, we impose the incoherent scalar initial
population satisfying
Eq.~\eqref{eq:benchmark_initial_saturation}
without deriving its earlier history. Nor do we
perform a matched comparison with a background
without Pauli blocking. The results thus concern
DM production in the specified cosmology, not the
isolated quantitative effect of Pauli blocking.

\section{Conclusions}
\label{sec:conclusions}

We have investigated heavy scalar dark matter
production through the Higgs portal during
Pauli-blocked seesaw reheating, using a
cosmological background obtained from
momentum-dependent kinetic equations
including Pauli blocking.

For the reference benchmark with
$m_s=5\,\mathrm{TeV}$ and
$T_{\max}\simeq526\,\mathrm{GeV}$,
thermal production alone reproduces the observed
relic abundance at
$\lambda_{Hs}\simeq0.00359$ and $0.250$,
corresponding to freeze-in and freeze-out
during reheating, respectively, within our
reduced kinetic description. Including primary
hard-thermal production with $\kappa=10^{-3}$
shifts these solutions to
$\lambda_{Hs}\simeq0.00348$ and $0.270$.
A consistency check with the annihilation term
switched off supports the freeze-in-dominated
interpretation of the low-coupling branch within
the adopted number-density approximation,
with the relative shift in the required coupling
increasing from approximately $0.06\%$ at
$5\,\mathrm{TeV}$ to $5.18\%$ at $10\,\mathrm{TeV}$.

The contribution of energetic Higgs particles
becomes increasingly important at larger
dark matter masses. In the reference background,
thermal production alone ceases to reproduce
the observed abundance between
$m_s=6.4$ and $6.5\,\mathrm{TeV}$,
whereas including primary hard-thermal
scatterings allows solutions up to
$m_s=10\,\mathrm{TeV}$ for $\kappa=10^{-3}$.
This is the largest mass investigated,
rather than a physical upper bound.
The extent of the viable mass range depends
sensitively on the assumed energy-loss rate.

The high-coupling branch also offers
prospects for direct detection.
At $m_s=5\,\mathrm{TeV}$, primary
hard-thermal production increases the
predicted spin-independent scattering
cross section from
$2.21\times10^{-47}\,\mathrm{cm}^2$
to $2.59\times10^{-47}\,\mathrm{cm}^2$.
Both predictions satisfy the observed
LZ 2025 constraint and lie above the
projected XLZD exclusion sensitivity
for 1000 tonne-years.
The high-coupling benchmark therefore
provides a potentially testable realization
of freeze-out during a nonstandard reheating
epoch, within the adopted number-density
description. By contrast, the low-coupling
branch remains well below the projected
XLZD sensitivity throughout the mass range
considered.
A future direct-detection signal would not,
however, uniquely establish the underlying
production history or the occurrence of
Pauli-blocked reheating.

Our results have been obtained for a specified
Pauli-blocked reheating background, using a
continuous-energy-loss approximation for the
primary energetic Higgs population and a
Maxwell-Boltzmann momentum ansatz for DM
annihilations. Within this framework, we find
that energetic RHN decay products can
significantly modify the relic-density solutions,
extend the range of viable DM masses, and
affect the predicted direct-detection rates.
A microscopic description of the full
thermalization cascade, momentum-resolved
DM kinetics, and the dynamical origin of the
assumed initial conditions lie beyond the
scope of the present study.

\acknowledgments

CC thanks Jo\~ao G. Rosa for carefully reading
the manuscript and for his valuable comments and suggestions.
CC is supported by Funda\c{c}\~ao para a Ci\^encia
e a Tecnologia (FCT), I.P., under grant
No.~IN1234CEECINST/00099/2021.
This work was supported by national funds through FCT,
under the research project with DOI
10.54499/UID/04564/2025, and by project
10.54499/2024.00252.CERN, funded by measure
RE-C06-i06.m02 - ``Reinforcement of funding for
International Partnerships in Science, Technology
and Innovation'' of the Recovery and Resilience
Plan (RRP), within the framework of the financing
contract signed between the Recover Portugal
Mission Structure (EMRP) and the Foundation
for Science and Technology, I.P. (FCT),
as an intermediate beneficiary.

\vspace{0.5cm}
\appendix

\section{Numerical convergence and consistency checks}
\label{app:numerical_convergence}

We summarize the numerical tests supporting
Sec.~\ref{sec:numerical_results}, distinguishing
discretization errors from uncertainties in the
physical approximations.


\subsection{Convergence of the reheating background}

The momentum-dependent kinetic equations are
solved on logarithmically spaced comoving-momentum
grids. The reference calculation uses 24 scalar
momentum intervals, 300 RHN momentum intervals,
and an eight-point angular quadrature.
The initial scalar population is nonrelativistic,
with a characteristic momentum width of
$0.01m_\phi$, while the RHN distribution spans
a broader momentum range as particles are
continuously produced during expansion.
The cosmological background is evolved using
a symmetric operator-splitting scheme for
the RHN decay and $\phi\leftrightarrow NN$
collision terms.

We first assess the sensitivity to the
time discretization by varying the logarithmic
scale-factor step,
$\Delta x=x_{i+1}-x_i$, with
$x=\ln(a/a_I)$, while keeping the momentum
and angular resolutions fixed.
Table~\ref{tab:quantum-background-convergence}
reports the resulting maximum temperature,
reheating temperature, and maximum RHN
occupation number.

\vspace{0.5cm}

\begin{table}[!htbp]
\centering
\begin{tabular}{cccc}
\hline
$\Delta x$
& $T_{\max}$ (GeV)
& $T_{\mathrm{rh}}$ (GeV)
& $f_N^{\max}$ \\
\hline
$0.040$    & $496.721$ & $84.985$ & $0.7640$ \\
$0.020$    & $510.855$ & $86.771$ & $0.8600$ \\
$0.010$    & $518.998$ & $87.188$ & $0.9377$ \\
$0.005$    & $523.409$ & $87.633$ & $0.9830$ \\
$0.0025$   & $525.757$ & $87.736$ & $1.0000$ \\
$0.00125$  & $526.003$ & $87.734$ & $1.0000$ \\
$0.000625$ & $526.003$ & $87.734$ & $1.0000$ \\
\hline
\end{tabular}
\caption{
Dependence of the reference quantum-statistical
reheating background on the logarithmic
scale-factor step $\Delta x$, with fixed
momentum and angular resolutions.
The quantity $f_N^{\max}$ denotes the
maximum RHN occupation attained during
the evolution.
}
\label{tab:quantum-background-convergence}
\end{table}

Both characteristic temperatures approach
stable values as the time step is reduced.
In particular, halving the reference step
from $\Delta x=0.00125$ to $0.000625$
leaves $T_{\max}\simeq526.0\,\mathrm{GeV}$
and $T_{\rm rh}\simeq87.7\,\mathrm{GeV}$
unchanged at the reported precision.
Over the same sequence of refinements,
the maximum RHN occupation approaches
the Pauli limit. This simultaneous behavior
does not establish a causal connection
between occupation saturation and numerical
convergence, nor does it determine the
convergence order of the integration scheme.

We next examine the dependence on the
momentum and angular discretizations.
Increasing the RHN momentum resolution
from 300 to 400 intervals changes
$T_{\max}$ by approximately $0.018\%$,
while the change in $T_{\rm rh}$ remains
below $0.001\%$. Increasing the angular
quadrature from 8 to 12 points leaves
both temperatures unchanged at the
quoted precision.

To assess the impact on dark matter
production, we also repeat the relic-density
calculation at $m_s=5\,\mathrm{TeV}$
using the refined RHN momentum grid.
The low-coupling solution changes from
approximately $\lambda_{Hs}=0.00359$
to $0.00358$, corresponding to
subpercent agreement.

As a separate comparison, the
occupation-cap approximation with
$f_{\rm cap}=1$ gives
$T_{\max}\simeq527.5\,\mathrm{GeV}$
and $T_{\rm rh}\simeq87.6\,\mathrm{GeV}$.
These values are close to those obtained
from the momentum-resolved calculation,
although agreement in the characteristic
temperatures does not imply equivalent
RHN momentum distributions.

Taken together, these checks support
the numerical stability of the
characteristic background temperatures
and the representative low-coupling
relic-density solution under the
refinements considered. They do not
establish full convergence of the
momentum-dependent distributions,
particularly since the scalar momentum
grid has not been independently refined.
Nor do they constitute an independent
reproduction of
Ref.~\cite{BernalFong2026}.

\subsection{Stability of the relic-density solutions}

For $m_s\gg T_{\max}$, thermal dark matter
production is strongly Boltzmann suppressed
and can be particularly sensitive to the
reheating history. We therefore examine
the numerical stability of the relic-density
solutions under refinements of both the
cosmological background and the evaluation
of the primary hard-thermal source.

We first compare the results obtained with
the reference time step $\Delta x=0.00125$
with those using $\Delta x=0.0025$.
For thermal plus primary hard-thermal
production, this refinement changes the
low- and high-coupling solutions by
approximately $0.3\%$ and $0.002\%$,
respectively.

The numerical integration of the primary
hard-thermal source introduces additional
discretization choices. At $\Delta x=0.0025$,
increasing the number of logarithmic energy
intervals from 64 to 128 changes either
coupling solution by less than $0.01\%$.
Similarly, varying the matching energy
$E_{\rm match}=\xi T$ over
$1.5\leq\xi\leq3$ produces comparably
small changes within the adopted
reduced prescription.

We also examine the stability of the
solutions at higher dark matter masses,
where the contribution of energetic Higgs
particles becomes particularly important.
For $m_s=10\,\mathrm{TeV}$ and
$\kappa=3\times10^{-3}$, increasing
the energy resolution from 64 to 128
intervals changes the maximum relic
abundance by approximately $0.1\%$,
without affecting the existence of
the two coupling solutions.

Overall, these tests support the numerical
stability of the reported relic-density
solutions under the temporal and
energy-grid refinements considered.
They do not, however, address the
additional physical effects associated
with the full microscopic thermalization
cascade, which is not included in
the present calculation.


\subsection{Consistency checks of the production regimes}

To characterize the production regimes discussed
in Sec.~\ref{sec:production-regimes}, we consider
the abundance ratio and the equilibrium
annihilation-rate ratio defined in
Eqs.~\eqref{eq:numerical_abundance_ratio}
and \eqref{eq:numerical_chemical_ratio},
respectively. The latter provides a
complementary diagnostic of the importance
of chemical interactions relative to
the expansion rate.

For $m_s=5\,\mathrm{TeV}$ and thermal plus
primary hard-thermal production with
$\kappa=10^{-3}$, we evaluate
$R_{\rm chem}$ using the refined
reheating background with $\Delta x=0.00125$
and the corresponding relic-density
coupling solutions. Near $T_{\max}$,
we obtain
$R_{\rm chem}\simeq2.87\times10^{-2}$
for the low-coupling branch and
$R_{\rm chem}\simeq1.73\times10^2$
for the high-coupling branch.
These values support the interpretation
of the two production regimes.

For the high-coupling branch,
$R_{\rm chem}$ decreases during cooling,
taking values of approximately $9.59$,
$1.13$, and $0.0319$ at
$T=300$, $250$, and $200\,\mathrm{GeV}$,
respectively. It crosses unity at
$T\simeq248\,\mathrm{GeV}$, consistently
with chemical decoupling during reheating.
Ongoing entropy production and the presence
of a nonthermal source prevent this crossing
from uniquely defining the freeze-out
temperature.

To assess the importance of primary
hard-thermal production after chemical
decoupling, we repeat the high-coupling
abundance evolution on the same refined
background, keeping the portal coupling
fixed and switching off the hard-thermal
source after the cooling-stage crossing
of $R_{\rm chem}=1$.
The resulting final relic abundance decreases
from $\Omega_s h^2\simeq 0.121$ to $0.119$,
corresponding to a relative decrease of
approximately $1.7\%$.
This diagnostic quantifies the sensitivity
to continued late-time injection rather
than the fraction of the final abundance
produced by hard-thermal scatterings.
It does not establish kinetic equilibrium
for the injected dark matter population.

We also estimate the efficiency of momentum
relaxation through elastic scattering of
nonrelativistic dark matter against thermal
Higgs particles. The corresponding rate
is approximated by
\begin{equation}
\Gamma_{\rm mom}\sim
\frac{T}{m_s}\,
n_h\frac{\lambda_{Hs}^2}{16\pi m_s^2},
\qquad
n_h\simeq\frac{4\zeta(3)}{\pi^2}T^3.
\end{equation}
The factor $T/m_s$ accounts parametrically
for momentum transfer per collision,
distinguishing the momentum-relaxation
rate from the total elastic-scattering
rate.

Evaluating this estimate on the refined
reheating background with $\Delta x=0.00125$,
we obtain $\Gamma_{\rm mom}/H\simeq7.15\times10^4$
near $T_{\max}$ for the high-coupling branch.
The ratio of the momentum-relaxation rate
to the equilibrium chemical-rate scale,
$\Gamma_{\rm mom}/
(n_s^{\rm eq}\langle\sigma v\rangle_T)$,
is approximately $4.14\times10^2$
at the same temperature.

At $T\simeq250\,\mathrm{GeV}$,
we find $\Gamma_{\rm mom}/H\simeq2.48\times10^6$
and
$\Gamma_{\rm mom}/
(n_s^{\rm eq}\langle\sigma v\rangle_T)
\simeq2.20\times10^6$.

These results indicate that momentum
relaxation can be efficient compared
with both cosmic expansion and chemical
interactions in the high-coupling regime.
Nevertheless, the relaxation rates
remain approximate nonrelativistic estimates,
rather than results from a momentum-resolved
elastic collision calculation. They support
the kinetic-equilibrium assumption but do
not independently establish the momentum
distribution of dark matter produced through
primary hard-thermal scatterings.


\subsection{Numerical precision and model dependence}

The preceding convergence tests indicate that
the numerical uncertainties are small compared
with the dependence on the phenomenological
energy-loss prescription. To illustrate this
distinction, we consider the high-coupling
relic-density solutions obtained at
$\Delta x=0.0025$ for different values
of $\kappa$:
\begin{equation}
\begin{aligned}
\lambda_{Hs}^{\rm high}
&\simeq0.2873,
&&\kappa=3\times10^{-4},\\
&\simeq0.2703,
&&\kappa=10^{-3},\\
&\simeq0.2532,
&&\kappa=10^{-2}.
\end{aligned}
\end{equation}
The variation in the required portal coupling
is substantially larger than the changes
observed under the temporal and energy-grid
refinements considered above. The dominant
sensitivity in this comparison therefore
arises from the assumed energy-loss rate,
rather than from numerical discretization.

These findings distinguish numerical
stability within the adopted reduced model
from the physical uncertainties associated
with the treatment of energetic particle
thermalization. In particular, the convergence
tests do not quantify the effects of
secondary particle production or the
full multi-species thermalization cascade.

\vspace{0.5cm}

\bibliographystyle{JHEP} 
\bibliography{biblio}

\end{document}